\documentclass[twocolumn]{aastex7}

\usepackage{amsmath}
\usepackage{amssymb}
\usepackage[utf8]{inputenc}
\usepackage{verbatim}
\usepackage{kotex}

\DeclareUnicodeCharacter{039B}{\ensuremath{\Lambda}}

\newcommand{\y}[1]{{\textcolor{red}{#1}}}

\newcommand{\z}[1]{{\textcolor{black}{#1}}}

\def\kpc{h^{-1}\,\rm{kpc}}

\begin{document}

\title{Living with Neighbors. VII. \z{Spiral--arm Winding and Interaction-driven Star Formation Enhancement in Spiral--Spiral Pairs}}

\author[orcid=0000-0003-0960-687X, sname='Zee']{Woong-Bae G. Zee}
\affiliation{School of Liberal Studies, Sejong University, Seoul 05006, Republic of Korea}
\affiliation{Department of Astronomy, Yonsei University, Seoul 03722, Republic of Korea}
\affiliation{Center for Galaxy Evolution Research, Yonsei University, Seoul 03722, Republic of Korea}
\email[show]{galaxy.wb.zi@gmail.com}  

\author[orcid=0000-0002-1842-4325, sname='Yoon']{Suk-Jin Yoon}
\affiliation{Department of Astronomy, Yonsei University, Seoul 03722, Republic of Korea}
\affiliation{Center for Galaxy Evolution Research, Yonsei University, Seoul 03722, Republic of Korea}
\email[show]{sjyoon0691@yonsei.ac.kr}

\begin{abstract}

\z{
We examine whether star formation (SF) enhancement in spiral--spiral pairs is associated with the relative apparent winding sense of their spiral arms. 
We measure winding from deprojected DESI Legacy Surveys images and compare target galaxies with isolated controls matched in redshift, stellar mass, and local density. 
Targets and companions use a single control-defined SF reference. 
The SF analysis contains 1,133 target entries. 
Same-winding systems have a larger fraction of entries with higher-SF companions than opposite-winding systems, 58.2\% and 53.3\%, respectively. 
At projected separations $r_{\rm Nei}\,<50\,\kpc$, the median target-to-control sSFR ratios are approximately 2.45 for same-winding systems and 1.66 for opposite-winding systems. 
For same-winding systems with higher- and lower-SF companions, the corresponding factors are $\sim2.6$ and $\sim2.1$.
Opposite-winding targets with lower-SF companions show a much weaker close-separation enhancement, $\sim1.2$ times the control value, with an uncertainty interval consistent with no enhancement. 
Fiber $\mathrm{EW}(\mathrm{H}\alpha)$ residuals increase toward close separation in both winding classes, while the $D_n(4000)$ profile of the opposite-winding systems with lower-SF companions remains comparatively close to zero. 
Seventeen MaNGA observations show centrally depressed $\mathrm{EW}(\mathrm{H}\alpha)$ in both lower-SF companion systems and centrally elevated $\mathrm{EW}(\mathrm{H}\alpha)$ in several higher-SF companion systems. 
These results suggest that the strength and spatial distribution of the SF response to interactions vary with the observed winding configuration and the companion's SF activity.
}

\end{abstract}


\section{Introduction}
\label{sec:intro}

\z{
Galaxy--galaxy interactions are an important channel of galaxy evolution in hierarchical structure formation. 
They can transform morphology, redistribute angular momentum, and regulate the conversion of cold gas into stars (\citealt{1972ApJ...178..623T}; \citealt{1991ApJ...370L..65B}; \citealt{1996ApJ...464..641M}; \citealt{2013MNRAS.430.1901H}). 
Observational studies show that galaxy pairs exhibit enhanced star formation (SF) relative to matched control samples, with the strength of the enhancement depending on projected separation, mass ratio, and interaction stage (\citealt{2000ApJ...530..660B}; \citealt{2003MNRAS.346.1189L}; \citealt{2008AJ....135.1877E}; \citealt{2010MNRAS.407.1514E}; \citealt{2012MNRAS.426..549S}; \citealt{2013MNRAS.433L..59P}; \citealt{2022MNRAS.516.1462T}). 
Simulations show that gravitational torques can drive gas inward and fuel nuclear starbursts, while tidal compression and turbulence can increase the abundance of dense gas and promote SF beyond the nucleus (\citealt{1994ApJ...431L...9M}; \citealt{1996ApJ...471..115B}; \citealt{2007A&A...468...61D}; \citealt{2010ApJ...720L.149T}; \citealt{2014MNRAS.442L..33R}; \citealt{2019MNRAS.485.1320M}).
}

\z{
The strength of interaction-driven SF depends on how the encounter changes both the gas supply and the conditions within the interstellar medium (ISM). 
Tidally induced non-axisymmetric structures can redistribute angular momentum and drive gas toward the center, while compression and changes in turbulence alter the abundance of dense gas (\citealt{1991ApJ...370L..65B}; \citealt{1996ApJ...464..641M}; \citealt{2010ApJ...720L.149T}; \citealt{2014MNRAS.442L..33R}; \citealt{2019MNRAS.485.1320M}).
An increased SFR can therefore reflect gas accumulation, a higher SF efficiency (SFE), or both. 
Using IllustrisTNG, \citet{2025MNRAS.537..915F} found that increased central gas content and SFE both contribute to the enhancement following pericentric passages. 
Recent COLIBRE simulations likewise found stronger SF enhancement at small separations and in central regions, although the predicted amplitude depends on numerical resolution (\citealt{2026arXiv260812132V}).
These results emphasize that the SF response depends on the redistribution and physical state of the gas, as well as on the gravitational perturbation. 
}

\z{
Hydrodynamical processes provide additional routes to enhancement or suppression. 
Where the gaseous components interact, shocks can dissipate energy and compress gas, promoting SF outside the regions reached by torque-driven inflows (\citealt{1992ApJ...387..152J}; \citealt{2004MNRAS.350..798B}).
Conversely, gas removal or interruption of accretion by a companion's hot halo has been proposed to explain suppressed SF in some pairs (\citealt{2019ApJ...882...14M}).
The companion's gas content and thermodynamic state may thus affect the outcome even at similar separation and mass ratio. 
Companion SF activity provides an observational constraint on these differences, but its sSFR is neither a direct measurement of the gas reservoir nor evidence of gas transfer. 
Moreover, the companion's SF can itself respond to the encounter, so its observed activity describes the state of the interacting system rather than an independently specified initial condition. 
}

\z{
The \emph{Living with Neighbors} series has examined these connections between companion properties, internal structure, and interaction-associated SF. 
Using matched isolated controls, \citet{2019ApJ...882...14M} found that SF enhancement increases with the SF activity of the companion and with decreasing separation, whereas quiescent companions are associated with suppression. 
They interpreted this contrast in terms of ISM interactions and changes in gas supply, including stripping and interruption of accretion. 
Subsequent studies investigated spin--orbit alignment in interacting halo and galaxy pairs (\citealt{2021ApJ...909...34M}; \citealt{2021ApJ...914...86A}).
Observationally, \citet{2024ApJ...963..141Z} found stronger SF enhancement in spiral--spiral pairs with better-aligned estimated disk axes, particularly when the companion is more actively star-forming. 
\citet{2025ApJ...994..269Z} further found that the association between bars and SF depends on companion activity: bars accompany stronger enhancement with star-forming companions and greater suppression with passive companions. 
These findings motivate examining observable disk properties together with companion SF activity.
}

\z{
Encounter geometry can influence both gravitational forcing and the subsequent gas response. 
Prograde and retrograde encounters are defined by the orientation of a disk's spin relative to the orbital angular momentum, and the two disks in a pair can have different spin--orbit configurations. 
Prograde, nearly coplanar passages often generate prominent tidal tails and spiral disturbances (\citealt{1972ApJ...178..623T}; \citealt{1988ApJ...331..699B}; \citealt{2008MNRAS.391.1137L}). 
Stronger morphological disturbances, however, do not imply a universally stronger SF enhancement. 
Controlled simulations have found higher SFE in retrograde encounters in some regimes, partly because strong prograde tides can displace gas into extended debris and reduce the reservoir available for a later central burst (\citealt{2007A&A...468...61D}; \citealt{2008A&A...492...31D}).
The timing and amplitude of SF consequently depend on how the encounter redistributes gas.
}

\z{
Spiral structure is relevant to this response because it participates in the redistribution and compression of disk gas. 
Spiral perturbations can produce shocks, concentrate molecular gas, and organize the locations of recent SF (\citealt{2002ApJ...570..132K}; \citealt{2006MNRAS.367..873D}; \citealt{2006ApJ...647..997S}).
The resulting concentration of SF does not necessarily imply a comparable increase in gas conversion efficiency: recent resolved observations find modest or absent average SFE enhancement in arms, substantial variation among galaxies, and differences between measures of efficiency (\citealt{2024A&A...687A.293Q}; \citealt{2025A&A...698A.296R}).
In interacting disks, tidal forcing can excite or amplify spiral patterns and change their subsequent evolution, producing gas structures and SF distributions that differ from those in isolation (\citealt{2010MNRAS.403..625D}; \citealt{2017MNRAS.468.4189P}; \citealt{2018MNRAS.474.5645P}).
The patterns themselves evolve with time (\citealt{2018MNRAS.474.5645P}; \citealt{2025A&A...702A.223B}).
}

\z{
The apparent spiral-arm winding sense offers a quantity that can be measured in large imaging samples of nearly face-on galaxies. 
Under the usual assumption that the arms trail the disk rotation, the two winding signs encode the signs of the line-of-sight spin components (\citealt{2008MNRAS.388.1686L}; \citealt{2009MNRAS.392.1225S}; \citealt{2019ApJ...886..133I}).
Same and opposite apparent winding then indicate matching and opposite signs of these components, respectively. 
This information is limited: inclination and position angle constrain a disk axis, but the near--far side ambiguity remains, and imaging does not determine the pair's orbital angular momentum. 
Same-winding systems therefore cannot be identified with prograde encounters, nor opposite-winding systems with retrograde encounters. 
Galaxy Zoo classifications and automated spiral-fitting methods have nevertheless demonstrated that apparent winding can be measured statistically, provided that classification biases and image-processing systematics are controlled (\citealt{2008MNRAS.388.1686L}; \citealt{2012ApJS..199...33D}; \citealt{2014ApJ...790...87D}).
We use the winding classes as morphology-defined populations at the observation epoch, without assuming that the classification remains fixed throughout an encounter. 
The question is whether this limited projected spin information is associated with differences in SF after accounting for companion activity and basic pair properties. 
}

\z{
A direct observational precedent is \citet{2014MNRAS.438.1784M}, who visually classified interacting spiral pairs with tidal tails into systems with matching and opposing apparent winding, termed co-rotating and counter-rotating in their study. 
Their parent selection used SDSS galaxies at $z\,<\,0.1$, with projected separations below $50\,\kpc$ and spectroscopic velocity differences below $500\,\mathrm{km\,s^{-1}}$, supplemented by photometric-redshift companions. 
For non-AGN galaxies, they found higher sSFRs and younger stellar populations in the opposite-winding group, with the contrast becoming stronger below $12\,\kpc$. 
Same-winding systems were approximately twice as numerous, an imbalance they discussed in terms of possible differences in initial conditions and evolutionary timescales. 
Their winding comparison was restricted to spiral pairs with clear tidal tails, favoring a population with conspicuous interaction signatures. 
Our sample instead requires measurable spiral structure in both members without imposing a tidal-tail requirement, and we quantify SF relative to matched isolated controls while separating companions by their SF activity. 
The two selections can therefore sample different stages and disk structures. 
This difference does not by itself explain any disagreement in the results, but it makes a reassessment necessary to establish how the winding--SF association depends on the selected population. 
}

\z{
Here we assemble a sample of nearly face-on spiral--spiral pairs with identifiable spiral structure in both members, using imaging from the Dark Energy Spectroscopic Instrument Legacy Surveys (DESI-LS) Data Release 8 (DR8; \citealt{2019AJ....157..168D}), together with matched isolated controls. 
We develop an automated pipeline to trace spiral structure and measure apparent winding, with quality cuts and reflected-image tests to assess classification stability. 
We then compare the SF properties of same- and opposite-winding systems as functions of projected separation and companion SF activity. 
The higher- and lower-SF companion classes are defined relative to a common isolated-control mass--sSFR relation, allowing both winding populations to be compared against the same reference. 
This approach tests whether the observed winding configuration carries information about the SF response beyond the difference associated with companion activity and basic pair properties. 
}

\z{
This paper is organized as follows.
Section~\ref{sec:data} describes the imaging and value-added catalogs, pair and control selection, spiral fitting and winding classification, and the definitions of companion SF activity and SF enhancement. 
It also presents the DESI fiber diagnostics and the MaNGA radial measurements. 
Section~\ref{sec:result} compares the SF distributions and separation-dependent enhancement of the winding and companion-SF subclasses, followed by the fiber diagnostic residuals of $\mathrm{EW}(\mathrm{H}\alpha)$ and $D_n(4000)$, with aperture-matched isolated controls, and individual MaNGA profiles. 
Section~\ref{sec:disk} discusses the physical interpretation, the limitations of the winding-based comparison and MaNGA subsample, and the relation to the findings of \citet{2014MNRAS.438.1784M}.}
Section~\ref{sec:sum} summarizes our conclusions. 
Throughout this paper, we adopt a standard $\Lambda$CDM cosmology with $\Omega_\textrm{m} = 0.3$, $\Omega_\Lambda = 0.7$, $H_{0} = 100 \, h \, \textrm{km} \, \textrm{s}^{-1} \textrm{Mpc}^{-1}$, and $h = 0.7$.

\section{Data and MethodoLogy}
\label{sec:data}

\subsection{Surveys and Physical Properties}

Our analysis uses optical imaging from the DESI Legacy Imaging Surveys (DESI-LS; \citealt{2019AJ....157..168D}; \citealt{2024AJ....168...58D}), with DR8 adopted as the parent imaging catalog.
DESI-LS combines the Dark Energy Camera Legacy Survey (DECaLS), the Beijing-Arizona Sky Survey (BASS), and the Mayall z-band Legacy Survey (MzLS), providing wide-area imaging in the optical $g,r,z$ bands. 
Source detection and model photometry are based on forward modeling of the images.
For the spiral arm measurements, we construct image cutouts from the DESI-LS Sky Viewer\footnote{\url{https://www.legacysurvey.org/viewer}} using the DR10 coadded image at each target position.
DR10 includes additional Dark Energy Camera (DECam) imaging in the southern footprint and improves the depth and uniformity in the regions relevant to our sample. 
We, therefore, use DR10 cutouts for arm tracing, which reduces failures caused by low-surface-brightness arm segments while keeping the parent target list fixed by the DR8 selection.

Stellar masses, star formation rates (SFRs), and spectroscopic redshifts are taken from the DESI value-added catalog (VAC)\footnote{Stellar Mass and Emission Line catalog \url{https://data.desi.lbl.gov/doc/releases/dr1/vac/stellar-mass-emline/}} of physical properties presented by \citet{2024A&A...691A.308S}. 
This catalog provides CIGALE-based spectral energy distribution (SED) estimates for more than 1.3 million DESI galaxies over a wide redshift range.
We cross-match the DESI VAC to the DESI-LS imaging catalog by sky position and retain objects with reliable VAC measurements.
We restrict the parent sample to $0.02<z<0.1$ and $\log(M_\star/M_\odot)>8.5$. 
These cuts help ensure physical property completeness in the nearby Universe and provide sufficient angular resolution for morphology and spiral-structure measurements.

To identify disk galaxies and select \z{disk galaxies with orientations} suitable for chirality measurements, we use the Galaxy Zoo DESI automated morphology catalog of \citet{2023MNRAS.526.4768W}. 
This catalog provides deep-learning predictions for $\sim8.7$ million bright galaxies in DESI-LS DR8.
We use the Galaxy Zoo DESI vote-fraction probabilities for disk presence, edge-on orientation, and spiral arms.
In the catalog notation, these are the featured-or-disk decision, the disk-edge-on \emph{`no''} decision, and the has-spiral arm \emph{`yes''} decision.
We define \z{sufficiently non-edge-on disks} by requiring $p_{\rm feature\text{-}or\text{-}disk}\geq0.27$ and $p_{\rm edge\text{-}on_{no}}\geq0.68$ (\citealt{2021MNRAS.507.4389G}; \citealt{2025ApJ...994..269Z}).
We further require visible spiral structure with $p_{\rm spiral\text{-}arm_{yes}}\geq0.5$.
These cuts remove ambiguous spheroid-dominated systems, exclude highly inclined disks for which arm winding is unreliable, and retain galaxies with spiral structures clear enough for automated arm tracing.

We quantify SF using the VAC SFR and define the specific star formation rate (sSFR) as ${\rm sSFR}\equiv{\rm SFR}/M_\star$. 
This reduces residual mass-dependent trends when interacting galaxies are compared with matched controls.
We remove systems whose line emission is classified as active galactic nuclei (AGN) or composite excitation using standard optical emission-line diagnostics.
Emission-line fluxes for H$\alpha$, H$\beta$, [N II]$\lambda6583$, and [O III]$\lambda5007$ are taken from the DESI \texttt{FastSpecFit} products through the VAC, and line signal-to-noise ratios are computed from the reported flux uncertainties.
We use the Baldwin–Phillips–Terlevich (BPT) framework (\citealt{1981PASP...93....5B}; \citealt{2001ApJ...556..121K}; \citealt{2003MNRAS.346.1055K}) to identify and exclude AGN/composite systems when all required lines are detected with sufficient significance to place a galaxy on the BPT diagram.
Galaxies with weak or undetected lines that cannot be reliably classified on the BPT diagram are retained. Thus, this step removes only objects classified as AGN/composite; it does not restrict the sample to BPT-selected star-forming galaxies.

\subsection{Pair Identification}
\label{sec:pair_identification}

We identify interacting pairs and isolated galaxies following the definitions used in the \emph{Living with Neighbors} series (\citealt{2019ApJ...882...14M}; \citealt{2024ApJ...963..141Z}; \citealt{2025ApJ...994..269Z}).
For each galaxy, we search for neighboring companions with a line-of-sight velocity difference of $\lvert \Delta v \rvert\,<\,1000\,\textrm{km}\,\textrm{s}^{-1}$ and a stellar mass ratio larger than 1:10.
Galaxies with no such companions within a projected separation of $r_{\rm Nei}\,<\,250\,\kpc$ are classified as ``purely isolated'' and used as the parent pool for the control sample.

We define an isolated one-to-one pair when the closest qualifying companion lies within $r_{\rm Nei}\,<\,250\,\kpc$, has a minimum angular separation of $3^{\prime\prime}$ to reduce photometric blending, and satisfies $\lvert \Delta v \rvert\,<\,300\,\textrm{km}\,\textrm{s}^{-1}$, as in \citet{2025ApJ...994..269Z}, which identified pairs using DESI-LS.
We also require a stellar mass ratio of $1:10$--$10:1$ to focus on major-to-intermediate interactions.
To isolate pair-specific effects, we exclude galaxies with multiple qualifying neighbors and apply a survey-edge cut, retaining only systems at least 4\,$h^{-1}\,{\rm Mpc}$ from the survey footprint boundary.
These criteria define the candidate interacting spiral--spiral pair sample before the final winding-quality selection.
Because the present study requires apparent chirality measurements for both galaxies in each pair, the final science sample is determined only after the spiral-arm fitting and visual validation steps described below.

\subsection{Spiral Arm Identification and Apparent Chirality}

Because this work tests whether relative apparent spiral chirality \z{is associated with} interaction-driven SF in spiral–spiral pairs, we need survey-scale winding measurements that are reproducible and stable.
This requires identifying spiral structure in each disk and assigning an \emph{apparent} winding sense, clockwise or counter-clockwise on the sky under a fixed display convention, while reducing the impact of bulges, bars, foreground stars, noise, and residual inclination.

Several methods have been used to characterize spiral structure.
Spiral presence and winding sense can be assigned by visual inspection, including expert morphology catalogs and citizen-science classifications such as Galaxy Zoo, which provide majority-vote clockwise or counter-clockwise labels for SDSS galaxies (e.g., \citealt{2008MNRAS.389.1179L}; \citealt{2009MNRAS.392.1225S}).
A second class of methods traces spiral arm segments in the image plane and fits analytic curves.
One widely used automated method is \texttt{SpArcFiRe} (Spiral Arc Finder and Reporter), which assumes that local spiral structure can be approximated by logarithmic-spiral arcs with well-defined pitch angles.
For a centered galaxy image, \texttt{SpArcFiRe} estimates local orientation, groups pixels into arm-like segments, and fits logarithmic-spiral arcs to each segment, yielding segment-level pitch angles and a chirality sign (\citealt{2014ApJ...790...87D}).
The pipeline was developed for large imaging surveys such as SDSS and produces ensemble measurements that are stable under reasonable changes in internal parameters.
Subsequent studies have combined \texttt{SpArcFiRe} measurements with human morphology, including Galaxy Zoo, to calibrate pitch-angle proxies and examine how spiral structure correlates with galaxy properties, including SF, across large samples (\citealt{2017MNRAS.472.2263H}).
Other work has highlighted selection and image-quality systematics. 
For example, tightly wound structures can be preferentially lost as images are degraded, biasing pitch-angle distributions in spiral-selected samples (\citealt{2018MNRAS.479.5532P}); controlled toy models have also been used to test algorithm performance (\citealt{2023MNRAS.526..830P}).

Fourier-domain methods provide a complementary approach.
They infer spiral structure by decomposing a deprojected disk image into logarithmic-spiral modes using a two-dimensional Fourier transform in $(\theta,\,\textrm{ln}\,r)$ space, where $\theta$ is the azimuthal angle in the deprojected galaxy plane, measured from the adopted disk center, and $r$ is the corresponding deprojected galactocentric radius (\citealt{1992A&AS...93..469P}; \citealt{2012ApJS..199...33D}).
In this formalism, a logarithmic spiral can be written as
\begin{equation}
\label{eq: spiral}
r(\theta)=r_{0}\,e^{k\theta},\,\,\,\textrm{tan}\,\psi=k\,,
\end{equation}
where $\psi$ is the constant pitch angle measured relative to the local azimuthal direction.
Equivalently, $\textrm{ln}\,r$ is linear in $\theta$, allowing logarithmic spirals to be represented naturally by Fourier modes in $(\theta,\,\textrm{ln}\,r)$ coordinates.
Once a fixed image-coordinate convention is adopted, the sign of the best-fitting pitch angle gives the apparent winding sense, or chirality, of the spiral pattern (i.e., whether $\theta$ increases counter-clockwise in the deprojected image; \citealt{2000A&A...359..932P}; \citealt{2012ApJS..199...33D}).

In this work, we use the \texttt{P2DFFT} framework, a parallel implementation of the \texttt{2DFFT} method (\citealt{2012ApJS..199...33D}).
\texttt{P2DFFT} searches over arm multiplicity $m$, radial fitting windows, and logarithmic-spiral Fourier parameters to recover a dominant pitch angle $\psi$ and its chirality.
The code evaluates Fourier amplitudes of the form
\begin{equation}
A(m,p) \;=\;
\int_{\theta_1}^{\theta_2}\int_{u_1}^{u_2}
I(u,\theta)\,
e^{-i\left(m\theta + p\,u\right)}\,
du\,d\theta,\,\,\,u\,\equiv\,\textrm{ln}\,r\,,
\label{eq:Amp_mp}
\end{equation}
and converts the best-fit $(m,\,p)$ to a pitch angle through $\psi=\textrm{arctan}(-m/p)$, with the sign convention set by the adopted $\theta$ direction and image handedness.
For this application, \citet{2020MNRAS.493.3854H} showed that \texttt{P2DFFT:TRACED} provides pitch angle estimates that are generally more accurate and precise than several common alternatives, including arm-segment fitting methods, across a wide range of pitch angles and for both barred and unbarred spirals.
\z{We use version 6.2 of the public \texttt{P2DFFT} software (\citealt{HewittTreuthardt2024P2DFFT}).}

\begin{figure*}
	\includegraphics[width=\textwidth]{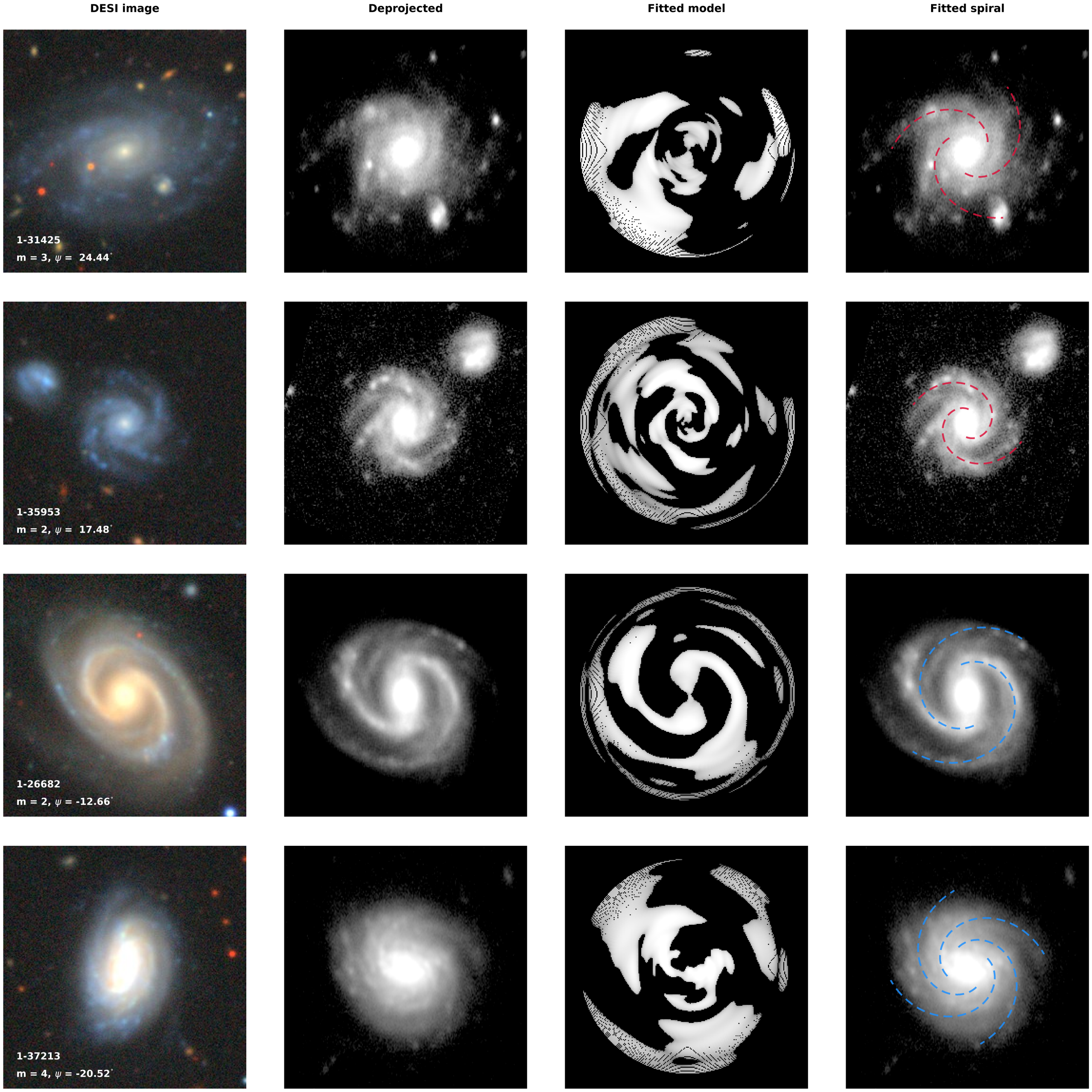}
    \caption{\z{
    Examples of the spiral-arm measurements. 
    From left to right, the columns show the DESI-LS color image, the masked and deprojected image, the fitted \texttt{P2DFFT} model, and the deprojected image with the fitted logarithmic spirals overlaid. 
    Labels give the galaxy ID, dominant arm multiplicity $m$, and pitch angle $\psi$. 
    Under the adopted image-coordinate convention, the upper two galaxies have counter-clockwise winding ($\psi\,>\,0$; red dashed curves), and the lower two have clockwise winding ($\psi\,<\,0$; blue dashed curves). 
    }}
    \label{fig:spiral_arm_measurements}
\end{figure*}

We begin with DESI-LS DR10 cutout images for the final analysis sample.
Before measuring spiral structure, we mask foreground stars and compact background sources.
Masked pixels are replaced with a local background estimate so that the large-scale disk structure is preserved without introducing sharp artifacts that can leak power into Fourier modes.
Because even nearly face-on disks have finite inclination, we deproject each galaxy before measuring $\psi$.
We fit elliptical isophotes with \texttt{photutils.isophote}, which implements the iterative ellipse-fitting algorithm of \citet{1987MNRAS.226..747J}, to estimate the outer-disk axis ratio $b/a$ and position angle (PA).
We define the effective disk boundary as the outermost stable ellipse enclosing pixels measurably above the local sky.
We then rotate the image so that the major axis lies along the $x$-axis and stretch the minor-axis direction by a factor of $(b/a)^{-1}=a/b$ to circularize the disk.
We repeat the fit–deprojection cycle until convergence, adopting tolerances of $\Delta\textrm{PA}\,<\,0.1^\circ$ and $b/a\,\rightarrow\,1$ within numerical precision.
This procedure removes residual rotations before the Fourier analysis.
It is implemented with \texttt{Astropy.Photutils}\footnote{\url{https://photutils.readthedocs.io/en/stable/}} (\citealt{2013A&A...558A..33A}; \citealt{2018AJ....156..123A}; \citealt{2022ApJ...935..167A}).
Figure~\ref{fig:spiral_arm_measurements} shows representative examples, including the original co-added DESI-LS image, the rotated and deprojected image, the best-fitting Fourier model, and the deprojected image with the inferred spiral curves overlaid.

We run \texttt{P2DFFT} on the star-masked, deprojected images.
The code returns the dominant arm multiplicity $m$ and the best-fitting $\psi$ over its optimized radial windows.
Since our main observable is chirality rather than $|\psi|$, we apply quality cuts that target the stability of the sign of $\psi$.
We reject galaxies for which the best-fit sign changes across plausible radial windows or for which the spiral signal is too weak to define a stable dominant mode.
We also perform spot-check validation, including mirrored-image tests, to confirm that the pipeline responds correctly to controlled handedness flips.
We encode the apparent winding sense of each galaxy as
\begin{equation}
\label{eq: sign}
s\,\equiv\,\psi/\lvert\psi\rvert\,.
\end{equation}
We define polar coordinates in the deprojected image plane, with $r$ as the deprojected galactocentric radius and $\theta$ measured counter-clockwise.
Under this convention, $\psi\,>\,0$ ($s=+1$) corresponds to a spiral that winds \emph{counterclockwise} as the radius increases, while $\psi\,<\,0$ ($s=-1$) corresponds to a spiral that winds \emph{clockwise} as the radius increases (see also, e.g., the sign conventions for logarithmic spirals in \citealt{2015A&A...578A..93B}; and the discussion of $\psi$ sign as a chirality indicator in the \texttt{P2DFFT} framework by \citealt{2020MNRAS.493.3854H}).

Starting from 3390 candidate pair-member galaxies, the AGN/composite rejection and the automated winding-quality requirements leave 2338 galaxies with usable apparent winding measurements.
We then visually inspect these galaxies and remove 58 cases in which the spiral structure is unclear or the handedness is evidently mis-measured, including objects affected by residual artifacts, ambiguous arm morphology, or bar-dominated structure.
\z{Before parity screening,} the winding-selected sample therefore contains 2280 galaxies, corresponding to 1140 interacting spiral--spiral pairs.
Among these galaxies, 1090 ($47.8\%$) are clockwise and 1190 ($52.2\%$) are counter-clockwise spirals.
\z{Both apparent winding directions are well represented in this selected sample. 
Large-sample studies, including Galaxy Zoo analyses with explicit bias controls, have found no compelling evidence for a global preference in apparent spiral handedness (e.g., \citealt{2008MNRAS.388.1686L}; \citealt{2024MNRAS.534.1553P}).}
For completeness, we note that some recent studies have reported large-scale anisotropies in spiral spin or winding statistics using DESI-LS \citep{2022MNRAS.516.2281S}, Hyper Suprime-Cam (HSC) imaging \citep{2024Symm...16.1389S}, and the JWST Advanced Deep Extragalactic Survey (JADES) \citep{2025MNRAS.538...76S}, with some interpretations invoking a preferred cosmic axis or global rotation \citep{2025MNRAS.538...76S}.

For each of the 1140 pairs, \z{before parity screening,} we classify the relative apparent chirality using the product $s_1s_2$, where $s_1$ and $s_2$ are the signs of $\psi$ for the two member galaxies.
Pairs with $s_1s_2=+1$ are classified as \emph{same-winding}, while pairs with $s_1s_2=-1$ are classified as \emph{opposite-winding}.
Following the terminology of \citet{2014MNRAS.438.1784M}, these two cases could be called ``co-rotating'' and ``counter-rotating,'' respectively.
However, apparent chirality in nearly face-on spirals does not uniquely determine the full three-dimensional spin vector, the near--far side of the disk, or whether the arms are leading or trailing.
We therefore use the more conservative terms \emph{same-winding} and \emph{opposite-winding} throughout this paper.
These terms refer only to the relative winding sense measured in the image plane and do not assume that the true three-dimensional rotation directions are known from morphology alone.
\z{Different three-dimensional spin orientations and encounter orbits can therefore fall within the same apparent-winding class. 
Deprojection improves the measurement of the arm pattern by correcting for apparent disk flattening, but does not resolve the near–far side ambiguity or recover the orbital angular momentum. 
Our comparison is consequently between populations defined by their observed winding at the time of observation. 
Section~\ref{sec:projection} tests whether the measured classifications show systematic differences in viewing orientation or reconstructed disk-axis geometry.}
\z{Determining the three-dimensional spin direction without assuming trailing arms generally requires resolved kinematics together with a near-side determination, for example, from dust asymmetry (e.g., \citealt{1958ApJ...127..487D}; \citealt{2003AJ....125..634B}; \citealt{2019ApJ...886..133I}; \citealt{2022ARA&A..60...73S}).}
\z{Among these 1140 pairs,} interacting pairs in our final sample, 576 ($50.5\%$) are classified as \emph{same-winding} and 564 ($49.5\%$) as \emph{opposite-winding}.
The two subsamples are therefore nearly balanced, with an approximately 1:1 ratio \z{and no large excess of either apparent-winding class before parity screening.}

\subsection{\z{Projection and chirality-consistency tests}}
\label{sec:projection}

\begin{figure*}
	\includegraphics[width=\textwidth]{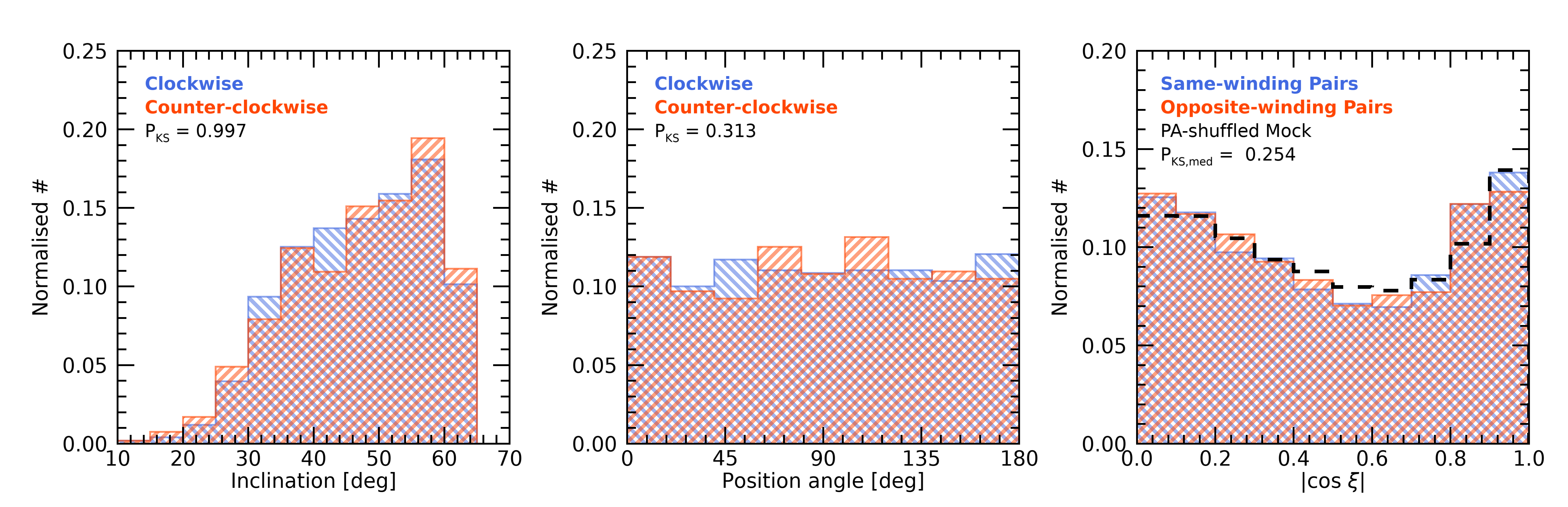}
    \caption{\z{
    Viewing-orientation and disk-axis geometry checks before parity screening, using 2280 galaxies in 1140 pairs. 
    Left and middle: normalized inclination and photometric position-angle distributions for individual clockwise (blue) and counter-clockwise (red) galaxies, measured before image deprojection, with $0^\circ\,\leq\,\mathrm{PA}\,<\,180^\circ$.
    The two-sample KS probabilities are 0.997 and 0.313, respectively. 
    Right: normalized distributions of the folded disk-axis alignment statistic $|\cos\xi|$ for same-winding (blue) and opposite-winding (red) pairs. 
    To evaluate the $P_{\rm KS}$ comparison across the near--far side ambiguity, one of the four allowed alignment solutions is drawn per pair in each of 10,000 realizations; the median probability is $P_{\rm KS}\,=\,0.254$. 
    The black dashed line shows the PA-shuffled comparison, which preserves sky positions, inclinations, and pair membership while shuffling the measured PAs. 
    The folded statistic is insensitive to the reversal of either disk normal and does not determine the spin--orbit configuration. 
    }}
    \label{fig:incli}
\end{figure*}

\z{
Because spiral-arm visibility and the recovery of apparent winding can depend on viewing geometry, we examine whether the winding labels are associated with systematic differences in disk orientation. 
The tests in Figure~\ref{fig:incli} use the winding-selected catalog of 2280 galaxies in 1140 physical pairs before the parity screening described below. 
The left and middle panels compare the inclination and photometric position angle distributions of individual clockwise (CW) and counter-clockwise (CCW) galaxies. 
Both quantities are measured by ellipse fitting to the original projected disks, before circularization for the spiral-arm analysis, with position angle defined over $0^\circ\,\leq\,\mathrm{PA}\,<\,180^\circ$. 
The normalized distributions are closely similar, with two-sample KS probabilities of $P_{\rm KS}=0.997$ for inclination and $0.313$ for PA. 
We therefore detect no systematic difference in these viewing-angle distributions between the individual CW and CCW populations. 
These comparisons concern the signs assigned to individual galaxies; they do not directly compare the viewing-angle distributions of same-winding and opposite-winding pairs. 
}

\z{
The right panel of Figure~\ref{fig:incli} tests relative disk-axis orientation at the pair level. 
Following photometric reconstruction methods used in spin-alignment studies (\citealt{2000ApJ...543L.107P}; \citealt{2002ApJ...567L.111L}; \citealt{2011ApJ...732...99L}; \citealt{2024ApJ...963..141Z}), we construct the allowed unit disk-normal vectors, $\hat{\boldsymbol{J}}$ from each galaxy's sky position, inclination, and PA under an oblate circular-disk approximation. 
The unresolved near--far side leaves two possible disk-axis orientations per galaxy and hence four combinations for each pair. 
For these combinations, we calculate the folded alignment statistic 
\begin{equation}
c_{ab}\equiv \left|\cos\,\xi_{ab}\right|
=\left|\hat{\boldsymbol{J}}_{1,a}\cdot
\hat{\boldsymbol{J}}_{2,b}\right|,
\qquad a,b\in \{+,\,-\} \, .
\end{equation}
Values near unity indicate nearly parallel disk axes after folding, whereas values near zero indicate nearly perpendicular axes. 
The four combinations for a given pair are correlated and need not yield four distinct values. 
We therefore randomly select one allowed value per physical pair in each Monte Carlo realization and perform a two-sample KS comparison between the winding classes. 
Across 10,000 realizations, the median probability is $P_{\rm KS}=0.254$, providing no clear evidence for a difference in the reconstructed folded-axis distributions. 
This median summarizes the comparisons across the unresolved geometric solutions; it is not a combined significance test or a demonstration of statistical equivalence. 
}

\z{
This pair-level comparison is relevant because \citet{2024ApJ...963..141Z} found that interaction-associated SF enhancement varies with estimated relative disk-axis alignment. 
A substantial difference in reconstructed alignment between our winding classes could therefore complicate the interpretation of their SF properties. 
The observed overlap reduces this particular concern under the adopted reconstruction. 
However, $|\cos\,\xi|$ is invariant under reversal of either disk normal, so it cannot distinguish parallel from antiparallel directed spins. 
It also contains no measurement of orbital angular momentum and cannot establish whether either galaxy is in a prograde or retrograde configuration. 
}

\z{
Both winding classes show enhanced probabilities near the low and high ends of $|\cos\,\xi|$. 
Requiring identifiable spiral structure in both members selects pairs with relatively low-to-moderate disk inclinations, which can affect the reconstructed alignment distribution. 
For pairs with similar projected disk orientations, the allowed tilt solutions can yield nearly parallel axes or, when the two inclinations sum to approximately $90^\circ$, nearly perpendicular axes. 
To examine whether this shape can arise from the viewing-angle selection and reconstruction procedure, we construct a PA-shuffled comparison. 
We retain the observed sky positions, inclinations, and pair membership, shuffle the measured PAs, and recompute the four allowed alignment solutions over 10,000 realizations. 
This procedure preserves the observed marginal inclination and PA distributions while disrupting the original pairwise PA associations. 
The resulting distribution, shown by the black dashed line in Figure~\ref{fig:incli}, reproduces the broad shape of both winding classes. 
The agreement indicates that the observed shape can be reproduced by the selected viewing geometries and reconstruction without retaining the measured pairwise PA associations. 
This comparison is conditioned on the selected sample; it does not establish isotropic three-dimensional spins or demonstrate that all projection effects have been removed. 
}

\z{
We separately test the parity response of the winding-measurement pipeline by reflecting all 2280 galaxy images and repeating the measurement. 
Image reflection reverses apparent winding, so a parity-consistent measurement should change the inferred sign from $s_i$ to $-s_i$. 
Mirrored-image tests have been used to investigate winding-classification and sample-selection biases (\citealt{2008MNRAS.388.1686L}; \citealt{2017MNRAS.466.3928H}). 
The inferred sign reverses as expected for 2265 galaxies, giving a parity-consistency rate of $99.34\%$. 
The remaining 15 galaxies ($0.66\%$) comprise seven originally CW and eight originally CCW objects, with no obvious numerical imbalance between the two winding directions. 
}

\z{
At the pair level, reflecting both members should preserve the relative winding class. 
With $W=s_1 s_2$, simultaneous reversal gives 
\begin{equation}
W^{\rm mir}
=s_1^{\rm mir}s_2^{\rm mir}
=(-s_1)(-s_2)
=W^{\rm orig} \, .
\end{equation}
This invariance is recovered for 1125 of the 1140 pairs ($98.68\%$). 
Each of the 15 remaining pairs contains exactly one galaxy whose sign fails to reverse; no pair contains two failures. 
Visual inspection shows that most failures involve weak, fragmented, or flocculent-like spiral patterns, for which arm tracing and the inferred pitch-angle sign are uncertain. 
High inclination is not a common feature of these cases. 
Their instability is thus consistent with ambiguous spiral measurements, although this inspection does not provide an independent calibration of classification accuracy. 
}

\z{
We exclude both members of each of these 15 parity-unstable pairs, leaving a morphology-screened catalog of 1125 physical pairs and 2250 galaxies. 
The exclusion uses the same reproducibility criterion for both winding directions and pair classes and does not use SF measurements. 
Parity consistency measures the stability of the inferred winding under image reflection; it does not independently verify the trailing-arm assumption or the true rotation direction. 
Together, the orientation comparisons and reflection screening provide complementary checks on individual viewing-angle distributions, reconstructed pair-axis geometry, and measurement reproducibility. 
They support a statistical comparison of the retained winding populations while leaving the near--far side ambiguity and orbital configuration unresolved. 
We therefore interpret the classes as observed morphological populations at the observation epoch, without assigning either a unique three-dimensional spin--orbit geometry. 
}

\subsection{Matched Control Sample}
\label{sec:matched}

\z{
To quantify SF enhancement, we compare target galaxies with matched controls drawn from the purely isolated parent pool. 
The control pool is subject to the same redshift, stellar-mass, morphology, face-on configuration, spiral-structure, AGN/composite rejection, and physical property quality requirements as the pair-member sample. 
Controls are matched in redshift ($|\Delta z|\,\leq\,0.005$), stellar mass ($|\Delta\log(M_\star/M_\odot)|\,\leq\,0.1$ dex), and local density ($|\Delta\log\Sigma|\,\leq\,0.1$ dex).
These quantities are matched to reduce differences in the observed SF distributions associated with sample selection and environment (\citealt{2016MNRAS.461.2589P}).
We estimate $\Sigma$ using adaptive kernel density estimation (\citealt{1986desd.book.....S}), following the implementation adopted in the preceding \emph{Living with Neighbors} analyses (\citealt{2019ApJ...882...14M}; \citealt{2024ApJ...963..141Z}; \citealt{2025ApJ...994..269Z}). 
SF is not used as a matching variable.
}

\z{
The retained SF analysis contains 1133 valid directed target entries, comprising 572 entries in same-winding systems and 561 in opposite-winding systems. 
Here an entry refers to a galaxy designated as the target together with its assigned companion; these counts should be distinguished from the number of unique physical pairs. 
The matched-control catalog used to construct the isolated reference contains 113,343 rows corresponding to 10,013 unique control galaxies. 
Repeated assignments represent the sampling of eligible controls within the matching tolerances, rather than additional independent galaxies. 
}

\begin{figure*}
	\includegraphics[width=\textwidth]{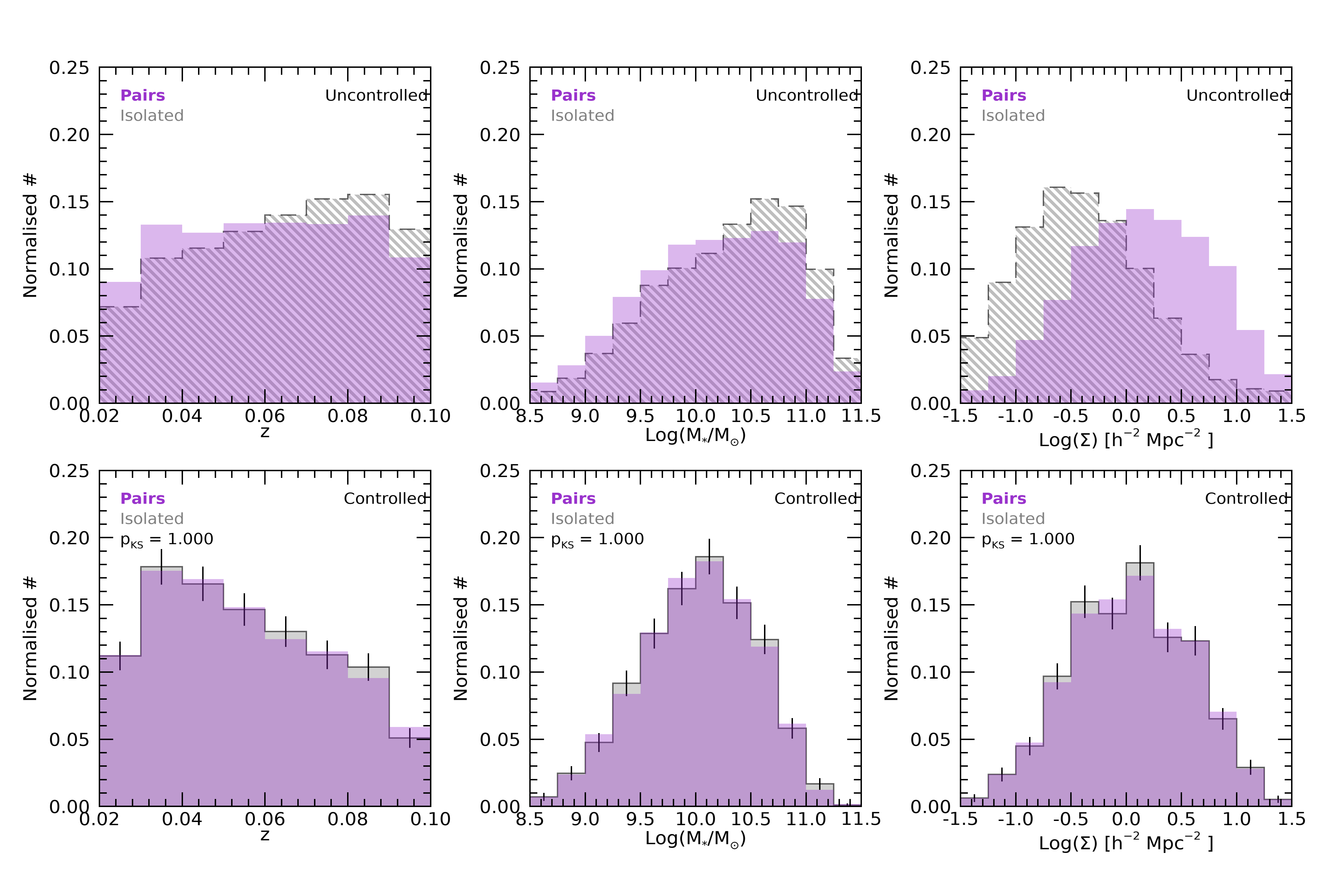}
    \caption{\z{
    Normalized distributions of redshift (left), stellar mass (middle), and local density (right), before and after isolated-control matching. 
    The upper row compares the pair member targets (purple) with the unmatched isolated pool (gray hatched histograms). 
    The lower row compares the targets with their matched isolated controls. 
    Black error bars show Poisson counting uncertainties, and the displayed $P_{\rm KS}$ are 1.000. 
    Matching uses $|\Delta z|\,\leq\,0.005$, $|\Delta \log(M_\star/M_\odot)|\,\leq\,0.1$ dex, and $|\Delta \log\Sigma|\,\leq\,0.1$ dex. 
    }}
    \label{fig:histograms}
\end{figure*}

\z{
Figure~\ref{fig:histograms} compares the redshift, stellar-mass, and local-density distributions before and after matching. 
In the upper panels, the target sample contains relatively more low-redshift and lower-mass galaxies than the unmatched isolated pool and is shifted toward higher local densities. 
These differences illustrate the need to control for sample composition before comparing SF activity. 
In the lower panels, the matched isolated controls closely reproduce the target distributions in all three quantities. 
The displayed $P_{\rm KS}$ round to 1.000 in each panel, indicating close agreement in the matched marginal distributions. 
}

\begin{figure*}
	\includegraphics[width=\textwidth]{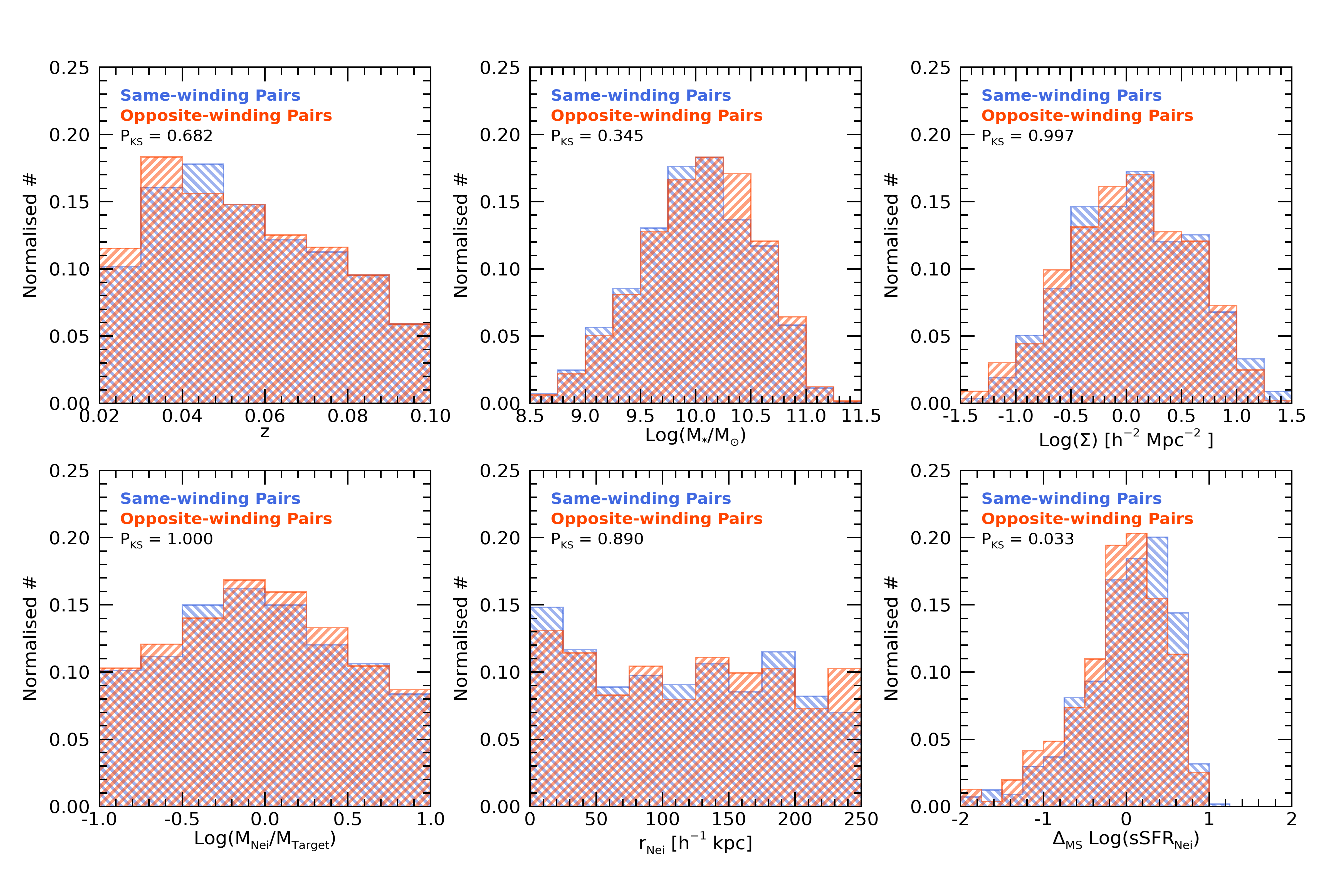}
    \caption{\z{
    Normalized property distributions of the same-winding (blue) and opposite-winding (red) target entries. 
    The upper row shows redshift (left), stellar mass (middle), and local density (right); the lower row shows the companion-to-target stellar mass ratio (left), projected companion separation (middle), and companion's sSFR residual from the common isolated-control reference (right).
    Each winding class is normalized separately, and $P_{\rm KS}$ are shown in each comparison. 
    }}
    \label{fig:winding_compare}
\end{figure*}

\begin{figure*}
	\includegraphics[width=\textwidth]{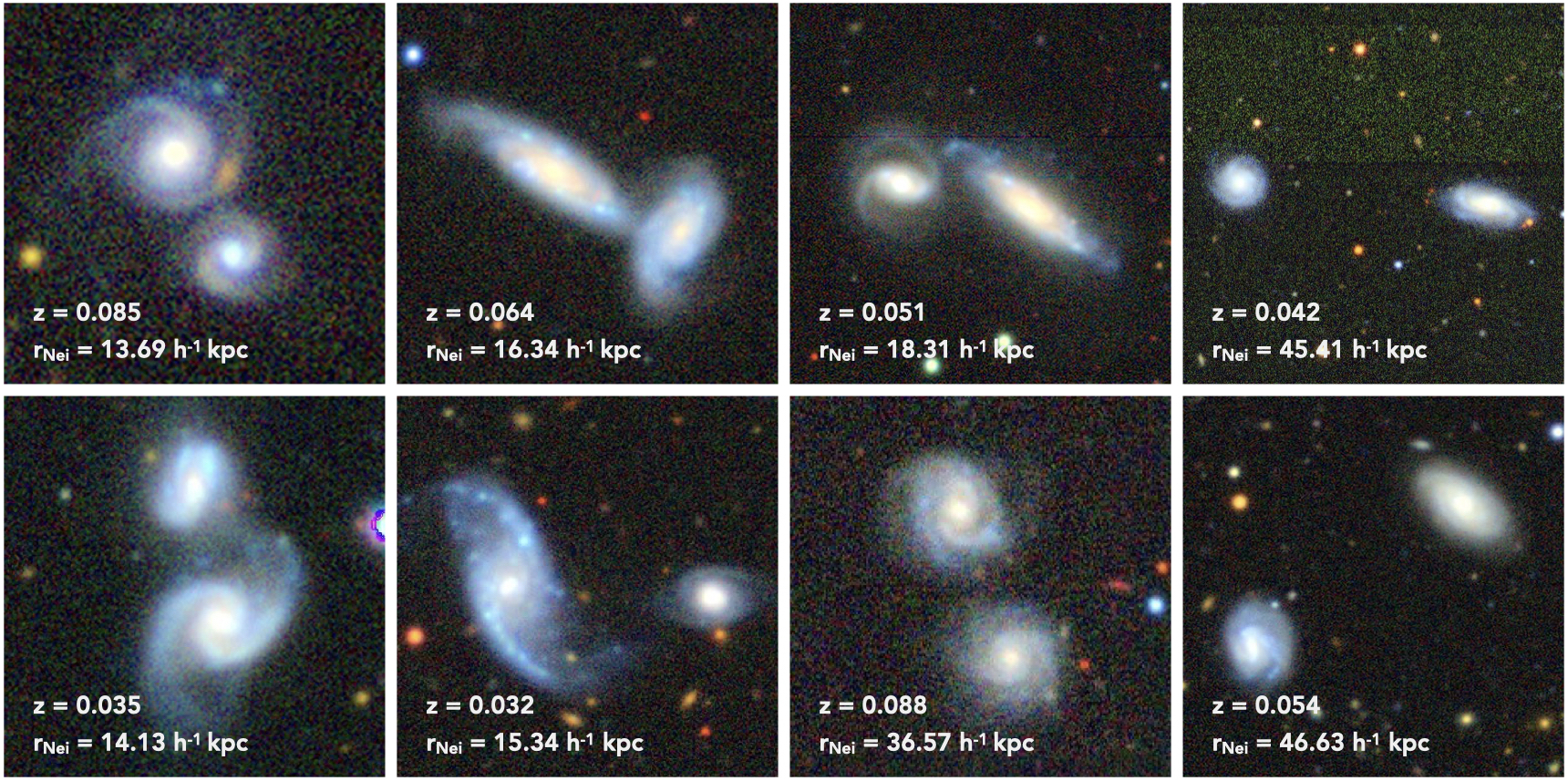}
    \caption{\z{
    Illustrative DESI-LS color images of spiral--spiral pairs with same apparent arm winding (upper row) and opposing apparent winding (lower row). 
    Each image is labeled with redshift and projected separation, $r_{\rm Nei}$, in $\kpc$.
    Within each row, the pairs are arranged from left to right in order of increasing  $r_{\rm Nei}$.
    }}
    \label{fig:poststamp}
\end{figure*}

\z{
Figure~\ref{fig:winding_compare} separately compares the basic properties of the same-winding and opposite-winding target populations. 
The displayed $P_{\rm KS}$ are $0.682$, $0.345$, $0.997$, $1.000$, and $0.890$ for redshift, stellar mass, local density, stellar-mass ratio, and projected separation, respectively.
These distributions substantially overlap, with no clear difference detected by the displayed tests. 
The companion-SF residual distribution shows a more noticeable difference, with opposite-winding systems tending to have less actively star-forming companions and a nominal probability of $P_{\rm KS}=0.033$. 
We therefore examine companion SF explicitly using the common isolated-control reference defined below. 
Figure~\ref{fig:poststamp} illustrates the same-winding and opposite-winding configurations with DESI-LS color images of spiral--spiral pairs.
}

\subsection{Companion's relative SF activity and measures of SF enhancement}
\label{sec:nearest}

\z{
Previous studies have shown that interaction-associated SF is related to the SF activity of the companion, including correlated SF response within pairs (\citealt{2012MNRAS.426..549S}) and the companion-dependent enhancement and suppression reported in the \emph{Living with Neighbors} series (\citealt{2019ApJ...882...14M}; \citealt{2024ApJ...963..141Z}; \citealt{2025ApJ...994..269Z}).
We therefore compare the winding classes while explicitly accounting for companion SF activity. 
Because sSFR depends on stellar mass, a fixed sSFR threshold would select different relative levels of activity at different masses. 
We instead classify companions by their offsets from a mass-dependent reference relation defined by the matched isolated controls. 
The same relation is used for target galaxies and companions, so their SF states are measured against a common baseline. 
}

\begin{figure*}
	\includegraphics[width=\textwidth]{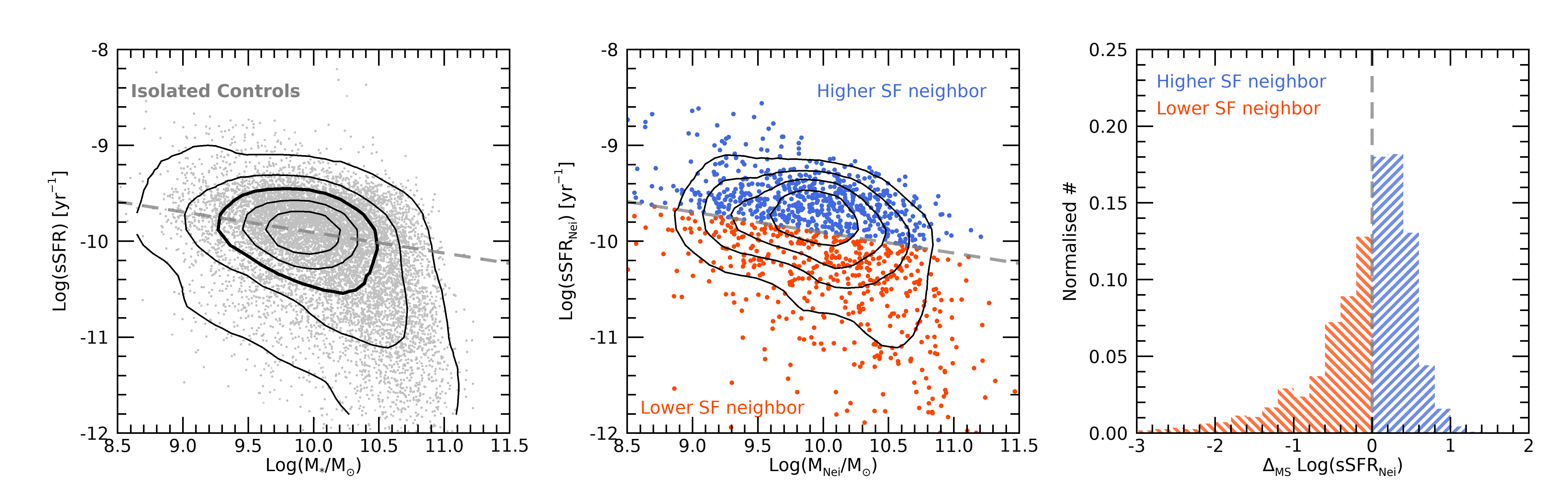}
    \caption{\z{
    Definition of relative companion SF activity using the matched isolated controls. 
    Left: the stellar-mass--sSFR distribution of control rows (gray points), with black density contours. 
    The thick contour denotes the empirical region used to fit the common reference relation, shown by the gray dashed line. 
    Middle: the companion's distribution and its density contours, with the same reference relation. 
    Blue and red points identify companions with relatively higher-SF, $\Delta_{\rm MS}\log(\rm sSFR_{\rm Nei})\,\geq\,0$, and lower-SF, $<\,0$, respectively. 
    Right: their residual histograms, normalized by the total number of companion entries, with the vertical dashed line marking zero. 
    Please note that higher-SF and lower-SF describe positions relative to the isolated control's reference and do not define star-forming and quenched populations. 
    }}
    \label{fig:sSFR_isolate_companion}
\end{figure*}

\z{
The left panel of Figure~\ref{fig:sSFR_isolate_companion} shows the stellar-mass--sSFR distribution of the isolated controls and the reference relation. 
We fit the central locus selected by the thick density contour, using 52,698 matched-control rows within the region. 
The fitting region corresponds to the third density contour level, in the adopted density map. 
The fitted relation is 
\begin{equation}
\label{eq}
\log[\mathrm{sSFR}/\mathrm{yr^{-1}}]
=-\,0.214 \log(M_\star/M_\odot) \, - \,7.764\, .
\end{equation}
We use this relation as an operational reference for the selected isolated spiral population, without assuming that it describes a universal SF main sequence. 
The coefficients are held fixed for all subsequent target and companion classifications. 
}

\z{
We define the sSFR offsets, $\Delta_{\rm MS}\log(\rm{sSFR})$ for both targets and companions relative to this common reference.
Positive offsets indicate higher sSFR than the isolated reference at the same stellar mass. 
We classify companions with $\Delta_{\rm MS}\log({\rm sSFR_{\rm Nei}})\,\geq\,0$ as relatively higher-SF and those with 
$\Delta_{\rm MS}\log({\rm sSFR_{\rm Nei}})\,<\,0$ as relatively lower-SF. 
The middle panel of Figure~\ref{fig:sSFR_isolate_companion} shows the companion distribution with this common reference, and the right panel shows the resulting residual distributions. 
Their separation at zero follows from the definition and is not evidence for two distinct populations. 
The labels describe relative activity within the selected spiral population; in particular, a lower-SF companion need not be quenched. 
}

\z{
Because the dividing relation is defined by the isolated controls, the classification does not impose equal numbers of higher- and lower-SF companions. 
The same-winding sample contains 333 target entries with higher-SF companions ($58.2\%$) and 239 with lower-SF companions ($41.8\%$). 
The corresponding numbers for opposite-winding systems are 299 ($53.3\%$) and 262 ($46.7\%$), respectively. 
These are directed target-entry counts, consistent with Section~\ref{sec:matched}, rather than counts of independent physical pairs. 
The higher-SF companion fraction is slightly larger in same-winding systems, possibly reflecting a stronger SF response in both members during the interaction, which is qualitatively consistent with weak SF conformity (\citealt{2006MNRAS.366....2W}; \citealt{2013MNRAS.430.1447K}; \citealt{2015ApJ...800...24K}; \citealt{2015MNRAS.452.1958H}; \citealt{2016MNRAS.461.2135H}; \citealt{2018MNRAS.477.2684T}; \citealt{2018MNRAS.480.2031C}; \citealt{2018MNRAS.477.3136S}; \citealt{2023MNRAS.523.1268W}; \citealt{2023ApJ...943...30O}; \citealt{2025A&A...703A.247L}).
Each target retains its assigned matched isolated controls, and the reference relation is not refitted separately for the four subclasses. 
}

\z{
The companion classification describes its observed SF state. 
Since both members can respond to the same encounter, companion activity may partly reflect interaction-induced changes rather than their initial conditions (\citealt{2012MNRAS.426..549S}).
The subclass comparisons therefore measure SF enhancement conditional on the companion's current activity. 
They do not directly measure its gas reservoir or establish that gas has been transferred between the galaxies. 
}

\z{
We separately quantify a target's sSFR enhancement relative to its assigned isolated control as 
\begin{equation}
Q_i(\mathrm{sSFR})
=\frac{\mathrm{sSFR}_{\rm t,\,i}}
{\mathrm{sSFR}_{\rm c,\,i_0}} \, ,
\end{equation}
where the subscript ${\rm c},\,i_0$ denotes the designated matched isolated control for target entry ${\rm t,\,i}$.
The denominator is the individual reference control used for that entry, rather than the fitted mass-sSFR relation. 
Thus, $Q(\rm sSFR)\,=\,1$ indicates equal target and control sSFR, while $Q(\rm sSFR)\,>\,1$ and $<\,1$ indicate enhancement and suppression relative to that control. 
}

\z{
The main-sequence offset, $\Delta_{\rm MS} \log(\rm sSFR)$, and the matched-control ratio consequently provide related but different comparisons. 
The former measures a galaxy's position relative to the common isolated locus; the latter measures its sSFR relative to a particular matched counterpart. 
Their relationship follows directly from the linear reference; 
\begin{equation}
\begin{aligned}
\log Q_i
={}& \Delta_{\rm MS}\log(\rm sSFR)_{\rm t,\,i}
-\Delta_{\rm MS}\log(\rm sSFR)_{\rm c,\,i_0}\\
&-0.214\,\left[
\log(M_{\rm t,\,i}/M_\odot)
-\log(M_{\rm c,\,i_0}/M_\odot)
\right]\,,
\end{aligned}
\end{equation}
Even for exactly matched masses, however, $10^{\Delta_{\rm MS}\log(\rm sSFR)_{\rm t,\,i}}$ generally differs from $Q_i$ because the individual control can lie above or below the reference locus. 
We therefore display both $\Delta_{\rm MS}\log(\rm sSFR)$ and $Q(\rm sSFR)$ in the Section~\ref{sec:result} distinguishing, a shift relative to the isolated reference sequence from enhancement relative to matched individual controls. 
We summarize the individual, untransformed $Q(\rm sSFR)$ values by their median. 
The separation profiles use five intervals of width $50\,\kpc$ over $0\,\leq\,r_{\rm Nei}\,\leq\,250\,\kpc$, with points placed at the median separation and at least five contributing systems required per interval. 
We use 10,000 bootstrap realizations, resampling physical systems and keeping the available member entries from each selected system together. 
The $16^{\rm th}$--$84^{\rm th}$ percentiles of the resulting median $Q(\rm sSFR)$ distributions define the uncertainty intervals. 
The assigned controls, fitted reference, and companion classifications are held fixed during resampling. 
These intervals describe uncertainty in each subclass estimate; they are not direct tests of the differences between subclasses.
}

\subsection{\z{DESI fiber EW and continuum-break residuals}}
\label{subsec:desifiber}

\z{
We use two diagnostics from the DESI spectra to examine whether the sSFR differences are accompanied by changes in emission-line strength and stellar populations: the rest-frame H$\alpha$ equivalent width, $\rm{EW}(\rm H \alpha)$, and the narrow $4000\,\AA$ break index, $D_n(4000)$ (\citealt{1999ApJ...527...54B}).
In spectra dominated by SF, H$\alpha$ emission traces recently formed massive stars, while its equivalent width measures the emission relative to the underlying stellar continuum. 
The $D_n(4000)$ index is sensitive to stellar age and metallicity (\citealt{2003MNRAS.341...33K}; \citealt{2003MNRAS.344.1000B}).
These diagnostics provide complementary information about recent SF and the stellar populations sampled by the fiber. 
}

\z{
To reduce fiber-aperture differences, we require finite positive angular size $R$ (\texttt{SHAPE\_R}) and size inverse variance $\mathrm{IVAR}_R$ (\texttt{SHAPE\_R\_IVAR}) in both target and control. 
Here $R$ is the catalog angular half-light radius, rather than an IFU radius. 
For a fiber radius of $0.75''$, define $a=0.75''/R$ and retain controls satisfying 
\begin{equation}
|\log(R_c/R_t)|\,<\,0.1\, .
\end{equation}
This criterion approximately matches the fraction of the galaxy's angular radius covered by the fiber. 
Differences in bulge fraction and radial light profile can still affect the fraction of light sampled. 
}

\z{
For equivalent width, both the target and control must have finite positive $\rm{EW}(\rm H \alpha)$ and uncertainty, with $\rm{EW}(\rm H \alpha)/\sigma_{\rm EW}\,\geq\,3$. 
For $D_n(4000)$, we require finite positive $D_n(4000)$ and uncertainty, independently of the EW detection criterion. 
A target is retained only if at least one control satisfies the aperture and quality requirements for the relevant diagnostic. 
We define $\delta_{\mathrm{EW}(\mathrm{H}\alpha)}$ as the target’s logarithmic H$\alpha$ equivalent width minus the median logarithmic equivalent width of its eligible controls, and $\delta_{D_n(4000)}$ as its $D_n(4000)$ minus the corresponding control median. 
The EW residual is measured in dex, while the $D_n(4000)$ residual is dimensionless.
Each diagnostic contributes one residual per retained target group. 
Because the quality selections are applied separately, the retained targets and control sets can differ between diagnostics; the retained sample sizes are reported in Section~\ref{sec:fiber_Ha_Dn}. 
The measured quantities and matched-control baselines are held fixed during resampling.
}

\subsection{Integral-field Spectroscopy Survey via MaNGA}
\label{subsec:datamanga}

\z{
To examine spatially resolved stellar-population and ISM properties, we cross-match our spiral--spiral pair catalog with the SDSS-IV MaNGA survey (Mapping Nearby Galaxies at Apache Point Observatory; \citealt{2015ApJ...798....7B}; \citealt{2016AJ....152..197Y}; \citealt{2017AJ....154...86W}). 
MaNGA provides optical integral-field spectroscopy covering approximately $3600$--$10300\,\AA$ for more than 10,000 nearby galaxies. 
The instrumentation and observing strategy are described by \citet{2015AJ....149...77D} and \citet{2015AJ....150...19L}.
We use the final SDSS-IV data release, DR17 (\citealt{2022ApJS..259...35A}), adopting the \texttt{HYB10-MILESHC-MASTARSSP} MAPS products from the MaNGA Data Analysis Pipeline (DAP; \citealt{2019AJ....158..231W}; \citealt{2019AJ....158..160B}).
}

\z{
The requirement that both pair members have identifiable spiral structure, together with the nearly face-on and close-pair selections, limits the overlap with MaNGA. 
The matched subset contains 17 observed pair members: eight in same-winding systems and nine in opposite-winding systems. 
The same-winding subset contains four members with lower-SF companions and four with higher-SF companions; the opposite-winding subset contains six members with lower-SF companions and three with higher-SF companions.
We use their individual radial profiles to examine internal variations associated with winding configuration and companion activity. 
This small subset provides a resolved comparison alongside the larger DESI analysis; we do not construct a matched isolated IFU control sample. 
}

\z{
For each galaxy, we use the DAP $\mathrm{EW}(\rm H\alpha)$ and $D_n(4000)$ maps as complementary diagnostics of recent SF and stellar populations. 
We retain positive $\mathrm{EW}(\rm H\alpha)$ measurements with valid inverse variance and H$\alpha$ flux $\mathrm{S/N}\,\geq\,3$.
For $D_n(4000)$, we multiply the measured index by the DAP velocity-dispersion correction, requiring valid positive correction factors and continuum $\mathrm{S/N}\,\geq\,3$.
The corresponding DAP quality masks are applied to both diagnostics. 
As in the DESI fiber analysis, $\mathrm{EW}(\rm H\alpha)$ depends on the underlying continuum, and $D_n(4000)$ is sensitive to both stellar age and metallicity. 
Neither quantity is converted into a resolved sSFR or a unique stellar age. 
}

\z{
Gas-phase metallicity is estimated from the DAP emission-line fluxes.
The absolute abundance scale depends on the adopted strong-line calibration (\citealt{2008ApJ...681.1183K}; \citealt{2013A&A...559A.114M}); we therefore use a single calibration throughout and emphasize relative radial behavior.
We adopt the N2 relation (\citealt{2004MNRAS.348L..59P})
\begin{equation}
12+\log({\rm O/H})\,=\,8.90\,+\,0.57\,\log\left(\frac{[{\rm N\,II}]\lambda6584}{\mathrm{H}\alpha}\right)\,.
\end{equation}
For this diagnostic, we require valid DAP masks and $\mathrm{S/N}\,\geq\,3$ in H$\alpha$, H$\beta$, [O III]$\lambda5007$, and [N II]$\lambda6584$.
We retain star-forming spaxels below the \citet{2003MNRAS.346.1055K} boundary in the [N II] Baldwin--Phillips--Terlevich diagram (\citealt{1981PASP...93....5B}) and restrict the N2 index to $-2.5\,<\,\log([\mathrm{N\,II}]/\mathrm{H}\alpha)\,<\,-0.3$. 
These excitation and line-ratio cuts apply only to the metallicity measurements; they are not imposed on the $\mathrm{EW}(\rm H\alpha)$ or $D_n(4000)$ profiles.
}

\z{
We construct radial profiles using the elliptical radius normalized by the effective radius, $R/R_e$, provided in the DAP \texttt{SPX\_ELLCOO} maps. 
For each galaxy, we adopt non-overlapping annuli with width $\delta=\max[0.25,\,\mathrm{FWHM}/R_e]$ in units of $R_e$, where FWHM is the larger of the reconstructed $g$- and $r$-band PSF FWHM values. 
The ratio $\mathrm{FWHM}/R_e$ ranges from 0.23 to 0.81, with a median of 0.40. 
Annuli extend to $R/R_e=2.5$, and bins truncated by this upper limit are excluded. 
We use the valid observed spaxels without requiring complete azimuthal coverage, so each annular summary describes the sampled region.
Each radial point is the median of at least five valid spaxels for the relevant diagnostic. 
The profiles summarize the diagnostic maps directly, rather than measurements from spectra stacked within annuli, and no polynomial smoothing is applied.
}

\z{
To compare internal radial contrasts, we measure a reference value from the valid spaxels in the annulus $1-\delta/2\,\leq\, R/R_e \,<\,1+\delta/2$, centered on one effective radius. 
At least five valid spaxels are required in this reference annulus for each diagnostic; otherwise, its residual profile is omitted. 
We subtract the corresponding reference level from each radial profile, expressing the $\mathrm{EW}(\rm H\alpha)$ contrast in logarithmic units and taking direct differences for $D_n(4000)$ and $12+\log({\rm O/H})$. 
The resulting quantities, $\Delta\log\mathrm{EW}(\mathrm{H}\alpha)$, $\Delta D_n(4000)$, and $\Delta[12+\log({\rm O/H})]$, measure departures from each galaxy's own reference annulus. 
Their baseline therefore differs from the matched isolated-control baseline used for the DESI fiber residuals in the preceding Section~\ref{subsec:desifiber}.
Although the adopted annulus widths account for the spatial resolution, neighboring annuli remain correlated through the PSF and covariance introduced by cube reconstruction (\citealt{2016AJ....152...83L}). 
We therefore interpret broad radial contrasts and do not attribute significance to structure narrower than the PSF. 
Given the small numbers in each subclass, the resolved measurements characterize individual systems and provide context for the larger-sample trends.
}

\section{Results}
\label{sec:result}

\subsection{\z{Companion SF Activity and the Winding-dependent SF Distributions}}

\begin{figure*}
	\includegraphics[width=\textwidth]{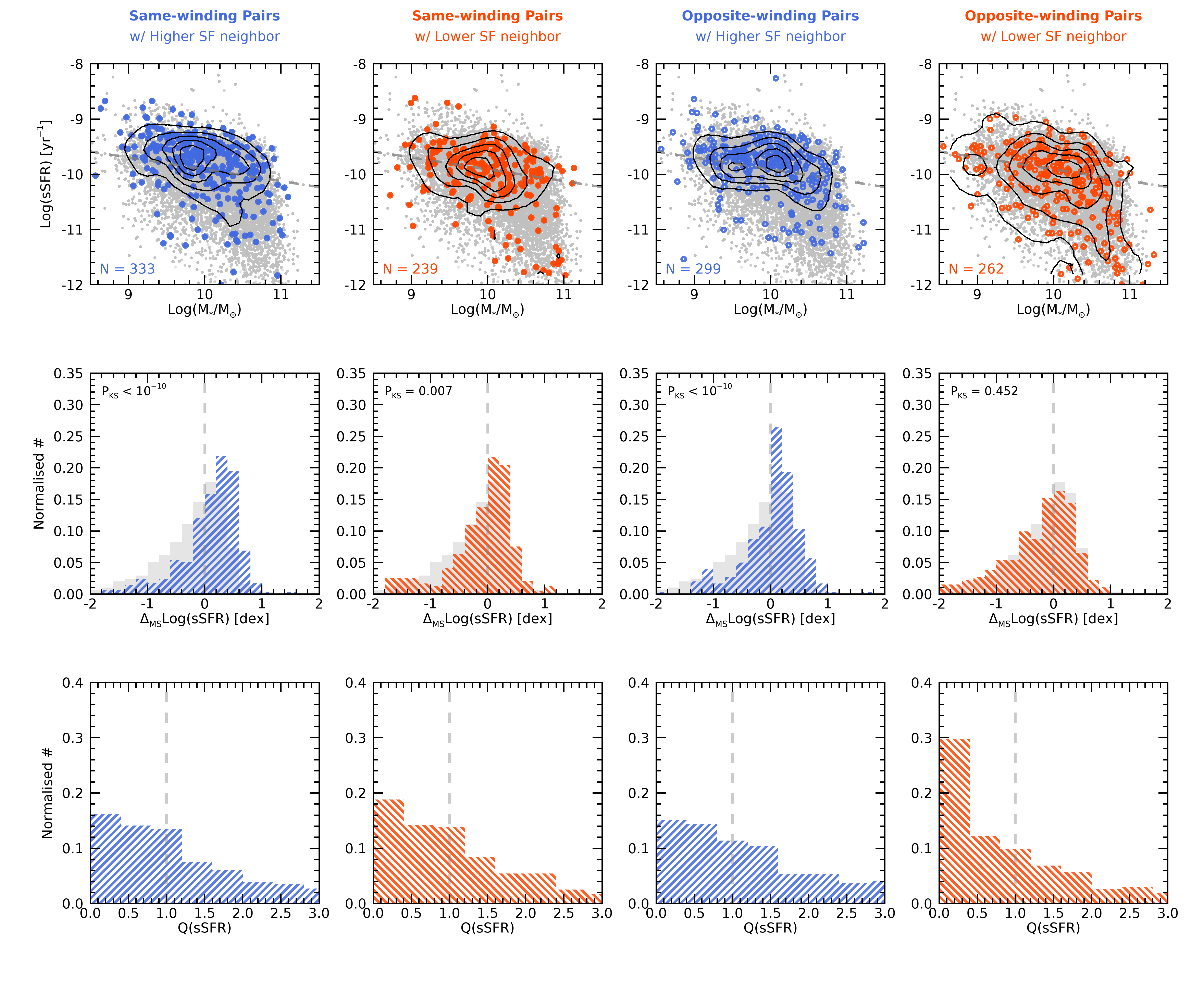}
    \caption{\z{
    SF distributions for the four winding and companion's SF activity subclasses. 
    From left to right, the columns show same-winding targets with higher-SF and lower-SF companions, followed by opposite-winding targets with higher-SF and lower-SF companions. 
    Blue and red colors identify higher-SF and lower-SF companions; filled and open symbols identify same-winding and opposite-winding systems. 
    The upper row shows target stellar mass versus sSFR, with gray matched-control points, black contours tracing each target subclass, and the common isolated-control reference shown by the gray dashed line. 
    $N$ denotes the number of directed target entries.
    The middle row compares normalized target residuals, $\Delta_{\rm MS}\log(\rm sSFR)$, with the matched-control residual distribution (gray) and the $P_{\rm KS}$ values are shown in each histogram. 
    The lower row shows the distributions of the individual target-to-control sSFR enhancement, $Q(\rm sSFR)$. 
    Vertical dashed lines mark zero sequence residual and $Q(\rm sSFR)\,=\,1$, respectively. 
    Histograms are normalized by the full number of entries in each sample. 
    }}
    \label{fig:four_histogram}
\end{figure*}

\z{
We first examine how interaction-associated SF varies with the SF activity of the closest companion, following the \emph{Living with Neighbors} series (\citealt{2019ApJ...882...14M}; \citealt{2024ApJ...963..141Z}; \citealt{2025ApJ...994..269Z}).
Figure~\ref{fig:four_histogram} compares the four subsamples defined jointly by relative apparent winding and companion SF activity. 
We use the common isolated-control reference introduced in Section~\ref{sec:nearest} to compare their stellar-mass--sSFR distributions and main-sequence residuals, $\Delta_{\rm MS}\log(\rm sSFR)$. 
}

\z{
Galaxies with relatively higher-SF companions are shifted toward positive residuals in both winding classes. 
Same-winding galaxies with lower-SF companions show a smaller displacement, while opposite-winding galaxies with lower-SF companions overlap the isolated-control distributions more closely. 
The nominal $P_{\rm KS}$ relative to the corresponding controls are $P_{\rm KS}<10^{-10}$, 0.007, $<10^{-10}$, and 0.452 for the same/higher, same/lower, opposite/higher, and opposite/lower subsamples, respectively. 
In particular, the opposite/lower subsample shows no clear shift toward enhanced SF and has a residual distribution broadly similar to that of its matched isolated controls.
The matched-control ratios, $Q(\rm sSFR)$, provide a complementary comparison. 
The opposite-winding subsample with lower-SF companions is most concentrated toward $Q(\rm sSFR)\,<\,1$, consistent with its small displacement from the isolated reference sequence. 
The other three subsamples have broader distributions extending toward larger enhancements. 
Thus, the weak response of the opposite/lower subsample appears in both the common-reference residuals and the individual matched-control ratios.
}

\z{
Same-winding systems also have a relatively higher-SF companion fraction than opposite-winding systems, $58.2\%$ compared with $53.3\%$. 
A stronger SF response in both members could contribute to this difference, since SF enhancements can be correlated within interacting pairs (\citealt{2012MNRAS.426..549S}).
Companion activity therefore carries information about the joint state of the system, while potentially also reflecting the encounter itself. 
We compare the winding classes within each companion-SF category below to distinguish their separation-dependent behavior from differences in the relative abundance of higher- and lower-SF companions. 
}

\subsection{\z{Dependence of SF Enhancement on Winding Sense and Separation}}

\begin{figure*}
	\includegraphics[width=\textwidth]{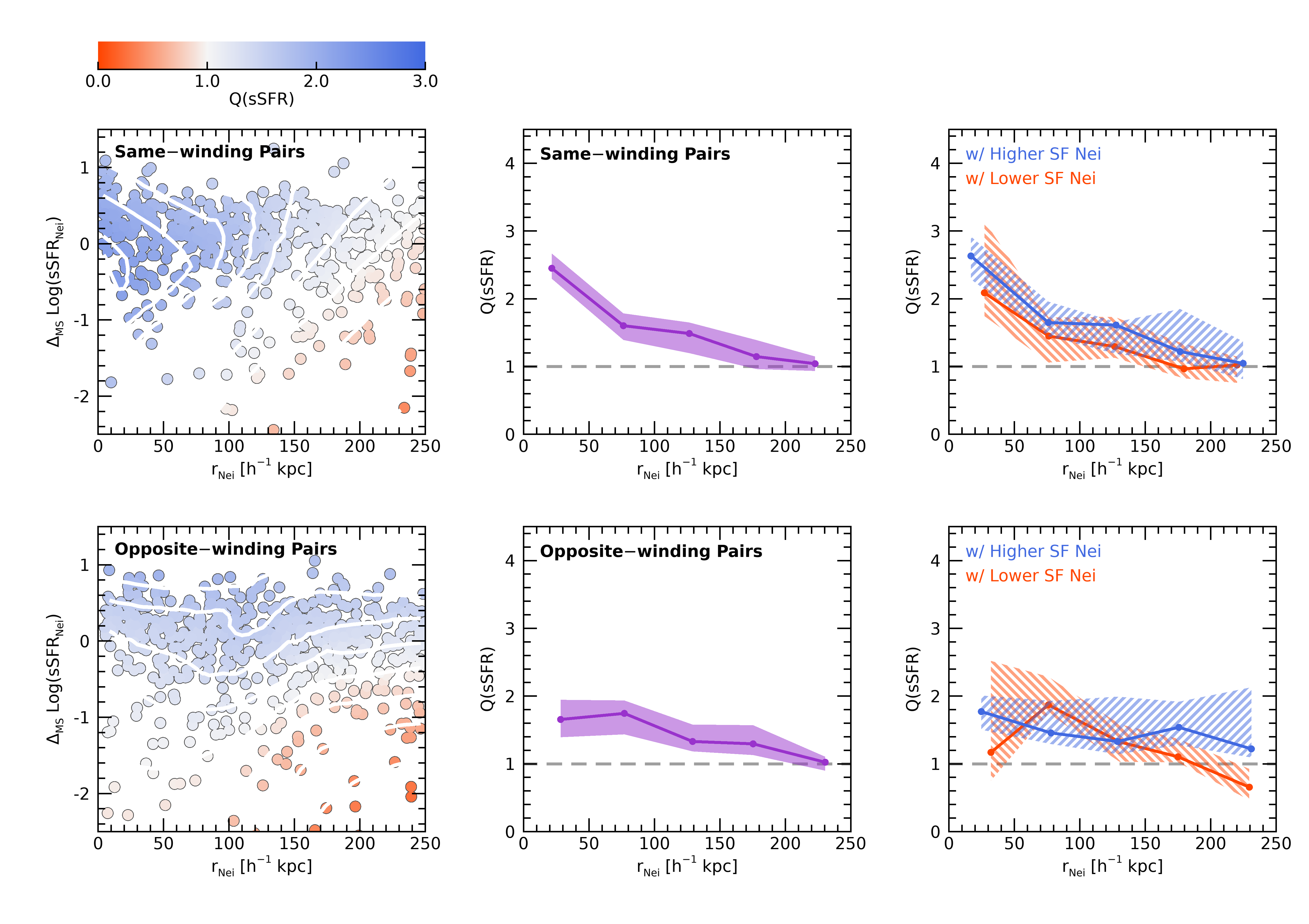}
    \caption{\z{
    Control-relative sSFR enhancement, $Q(\rm sSFR)$, as a function of projected separation, $r_{\rm Nei}$, and companion's relative SF activity, $\Delta_{\rm MS}\log(\rm sSFR_{\rm Nei})$. 
    The upper and lower rows show the results of same-winding and opposite-winding systems. 
    Left: distribution of targets' values in the $r_{\rm Nei}$--$\Delta_{\rm MS}\log(\rm sSFR_{\rm Nei})$ plane, with the color gradient indicating $Q(\rm sSFR)$ relative to the control sample, and white contours trace the same surface. 
    Middle: median $Q(\rm sSFR)$ in five $50\,\kpc$ separation intervals for each full winding class (purple). 
    Right: the corresponding medians for higher-SF (blue) and lower-SF (red) companions. 
    Points are placed at the median separation of each bin. 
    Shaded bands give the pointwise $16^{\rm th}$--$84^{\rm th}$ percentiles of the pair bootstrap, retaining at least five contributing systems per bin and resampling the available members of each pair together. 
    Horizontal dashed lines mark $Q\,=\,1$.
    }}
    \label{fig:color_contour}
\end{figure*}

\z{
Figure~\ref{fig:color_contour} shows how $Q(\rm sSFR)$ varies with projected separation, $r_{\rm Nei}$, and companion activity, $\Delta_{\rm MS}\log(\rm sSFR_{\rm Nei})$. 
The two-dimensional distributions suggest different patterns in the two winding classes. 
In same-winding systems, enhanced SF extends across a broad range of companion activity at small separations. 
The approximately constant-$Q$ contours are more nearly vertical, indicating a stronger variation with separation. 
In opposite-winding systems, the contours are more nearly horizontal over much of the populated region, and larger enhancements are preferentially associated with more active companions. 
}

\z{
For the full same-winding sample, the enhancement increases from approximately unity at $200\,\leq\,r_{\rm Nei}\,\leq\,250\,\kpc$ to $Q\,\simeq\,2.45^{+0.22}_{-0.15}$ at $r_{\rm Nei}\,<\,50\,\kpc$. 
The corresponding close-bin estimate for opposite-winding systems is $Q\,\simeq\,1.66^{+0.23}_{-0.27}$. 
Same-winding galaxies therefore have approximately 1.5 times the control-relative enhancement of opposite-winding galaxies in the closest bin. 
The contrast is strongest at small separation and is not a uniform offset across the full separation range. 
At $50\,\leq\,r_{\rm Nei}\,<\,100\,\kpc$, for example, the full-class estimates are approximately 1.6 and 1.75 for same- and opposite-winding systems, respectively. 
}

\z{
Both companion-SF subsamples in same-winding systems show an overall increase toward small separations. 
In the closest bin, galaxies with higher-SF companions reach $Q\,\simeq\,2.63^{+0.23}_{-0.34}$, compared with $Q\,\simeq\,2.11^{+1.07}_{-0.34}$ for those with lower-SF companions. 
Their uncertainty intervals overlap, and the higher-SF subsample does not remain above the lower-SF subsample at every separation. 
Nevertheless, elevated SF is evident in close same-winding systems on both sides of the companion reference sequence. 
A companion lying below that sequence therefore does not preclude a substantial SF response in this winding class. 
}

\z{
Opposite-winding galaxies with higher-SF companions also show enhanced SF at small separation, with $Q\,\simeq\,1.81^{+0.24}_{-0.29}$ in the closest bin. 
Those with lower-SF companions have a much weaker estimate, $Q\,\simeq\,1.17^{+1.35}_{-0.42}$, with an approximate $16^{\rm th}$--$84^{\rm th}$ percentile interval of $0.8$--$2.5$.
This interval includes unity and also permits substantial enhancement, so the close-bin response remains weakly constrained. 
The same subclass reaches $Q\,\simeq\,1.94^{+0.40}_{-0.19}$ at $50$--$100\,\kpc$. 
We describe the decline toward the closest bin as tentative, without assigning it a distinct interaction stage.
}

\z{
Table~\ref{tab:sf_enhancement_summary} summarizes the closest-bin measurements. 
The point estimates are larger for same-winding systems within both companion-SF classes, although the subclass intervals overlap. 
The clearest empirical distinction is that close same-winding systems retain substantial enhancement with either companion class, whereas the opposite-winding population has its weakest close-bin response when the companion has relatively lower-SF activity. 
The preference for stronger enhancement with more active companions is qualitatively consistent with earlier pair studies and the preceding \emph{Living with Neighbors} analyses (\citealt{2012MNRAS.426..549S}; \citealt{2019ApJ...882...14M}; \citealt{2024ApJ...963..141Z}; \citealt{2025ApJ...994..269Z}).
These comparisons motivate considering apparent winding and companion's SF activity jointly when describing the close-pair SF response.
}

\begin{table*}
\centering
\small
\renewcommand{\arraystretch}{1.05}
\caption{\z{Summary of median sSFR enhancement, $Q(\rm sSFR)$, over the full range $0\,\leq\,r_{\rm Nei}\,\leq\,250\,\kpc$ and for close separation $0\,\leq\,r_{\rm Nei}\,<50\,\kpc$.
$N$ gives the number of directed target entries over the full range. 
All enhancement estimates and asymmetric uncertainties are calculated by using 10,000 bootstrap realizations.
Asymmetric uncertainties give the offsets to the $16^{\rm th}$ and $84^{\rm th}$ percentiles.}}
\label{tab:sf_enhancement_summary}
\vspace{4pt}

\begin{tabular}{llccc}
\hline\hline
Winding sense & Companion's SF & $N$ &
\multicolumn{2}{c}{$Q(\mathrm{sSFR})$} \\
 & & & All separations &
$r_{\rm Nei}<50\,h^{-1}\,\mathrm{kpc}$ \\
\hline\hline

Same-winding & All & 572
& $1.44^{+0.09}_{-0.09}$
& $2.45^{+0.22}_{-0.15}$ \\

 & Higher-SF & 333
& $1.63^{+0.14}_{-0.13}$
& $2.63^{+0.23}_{-0.34}$ \\

 & Lower-SF & 239
& $1.40^{+0.2}_{-0.2}$
& $2.11^{+1.07}_{-0.34}$ \\
\hline

Opposite-winding & All & 561
& $1.36^{+0.10}_{-0.09}$
& $1.66^{+0.23}_{-0.27}$ \\

 & Higher-SF & 299
& $1.51^{+0.20}_{-0.10}$
& $1.81^{+0.24}_{-0.29}$ \\

 & Lower-SF & 262
& $1.15^{+0.18}_{-0.19}$
& $1.17^{+1.35}_{-0.42}$ \\

\hline\hline
\end{tabular}
\end{table*}

\subsection{\z{SF Enhancement in Primary and Secondary Members}}

\begin{figure*}
	\includegraphics[width=\textwidth]{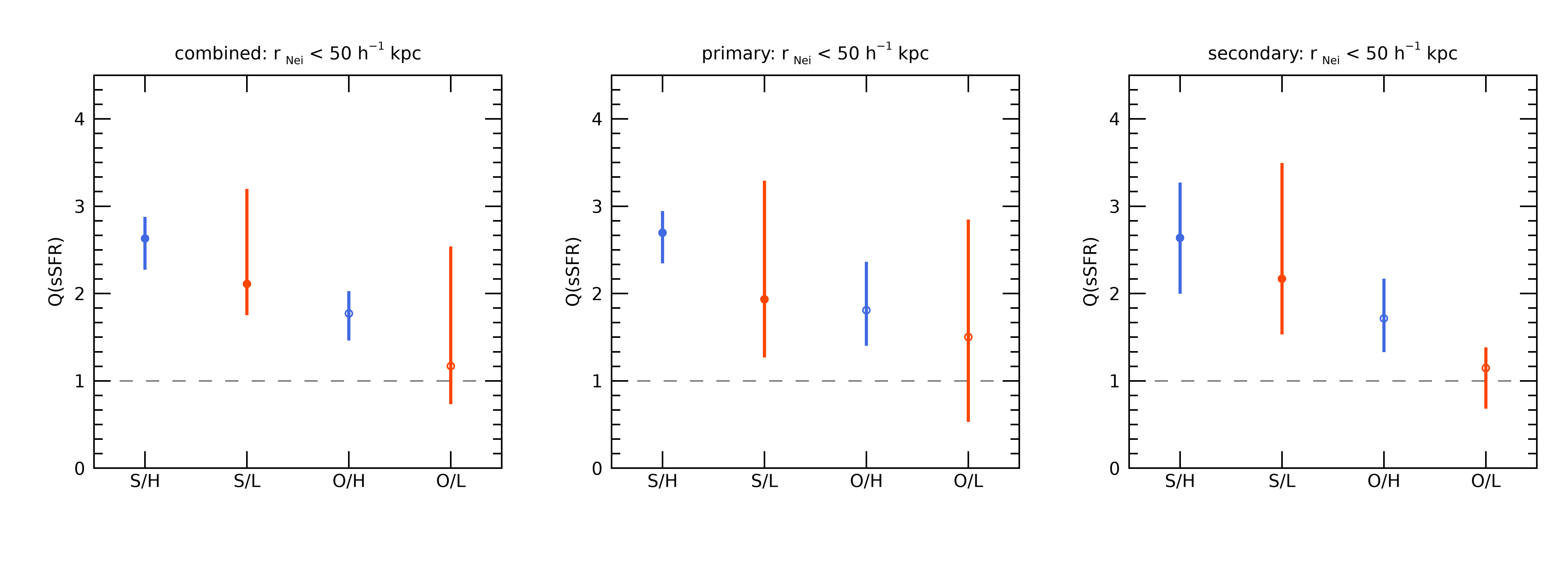}
    \caption{\z{
    Median sSFR enhancement, $Q(\mathrm{sSFR})$, for pair members at $r_{\rm Nei}<50\,\kpc$.
    The left, middle, and right panels show the combined sample, primary members, and secondary members, respectively. 
    Primaries and secondaries are the more and less massive members of each pair. 
    Blue and red symbols indicate systems with relatively higher-SF and lower-SF companions, while filled and open circles denote same- and opposite-winding systems.
    The horizontal axis labels identify the four combinations: same/higher (S/H), same/lower (S/L), opposite/higher (O/H), and opposite/lower (O/L). 
    Points show the median enhancement relative to the assigned matched isolated controls, and vertical bars span the $16^{\rm th}$--$84^{\rm th}$ percentiles of the bootstrap distributions, with member entries from the same physical system resampled together. 
    The horizontal dashed line marks $Q(\mathrm{sSFR})\,=\,1$, corresponding to no enhancement relative to the controls.}}
    \label{fig:primary_secondary}
\end{figure*}

\z{We next examine whether the close-pair winding dependence is also present when primary and secondary members are considered separately. 
We identify the more massive member of each pair as the primary and the less massive member as the secondary ($M_{\rm pri}\,>\,M_{\rm sec}$), using the same stellar-mass estimates adopted throughout the analysis. 
Figure~\ref{fig:primary_secondary} compares the median $Q(\mathrm{sSFR})$ for the combined sample and the two mass ranks at $r_{\rm Nei}\,<\,50\,\kpc$, where the winding contrast is most pronounced. 
We retain the assigned isolated controls and companion-SF classifications. 
The bootstrap resamples physical systems jointly, preserving the dependence between member entries belonging to the same system.}

\z{Among primary galaxies, same-winding systems have larger enhancement estimates than opposite-winding systems within both companion-SF classes. 
The same-winding estimates are $Q\simeq2.70^{+0.24}_{-0.35}$ with higher-SF companions and $1.93^{+1.36}_{-0.66}$ with lower-SF companions.
The corresponding opposite-winding estimates are $1.81^{+0.55}_{-0.41}$ and $1.50^{+1.34}_{-0.96}$.
The opposite/lower subclass has the lowest enhancement estimate, but its broad uncertainty interval includes unity and also allows substantial SF enhancement.}

\z{Secondary galaxies reproduce a similar trend. 
Their same-winding estimates are $Q\simeq2.64^{+0.63}_{-0.63}$ with higher-SF companions and $2.17^{+1.32}_{-0.64}$ with the lower-SF companions, compared with $1.71^{+0.46}_{-0.38}$ and $1.15^{+0.23}_{-0.47}$ for opposite-winding systems. 
The opposite/lower estimate again lies closest to unity, which remains within its uncertainty interval. 
By contrast, the same-winding secondaries retain elevated $Q(\rm sSFR)$ estimates with either companion class. 
The weak close-pair response of opposite-winding galaxies with lower-SF companions is therefore not confined to the more massive members.}

\z{Requiring identifiable spiral arms in both pair members restricts the available population before it is divided by winding, companion's SF activity, separation, and mass rank. 
Several resulting subclasses therefore retain broad, asymmetric uncertainty intervals, particularly among galaxies with lower-SF companions. 
The rank-separated measurements support a common qualitative pattern, including the comparatively weak opposite/lower response, but the individual intervals do not establish a statistically significant winding contrast within each mass rank or a primary--secondary difference.}

\subsection{\z{Fiber $\mathrm{EW}(\rm H \alpha)$ and $D_n(4000)$ diagnostics}}
\label{sec:fiber_Ha_Dn}

\begin{figure*}
	\includegraphics[width=\textwidth]{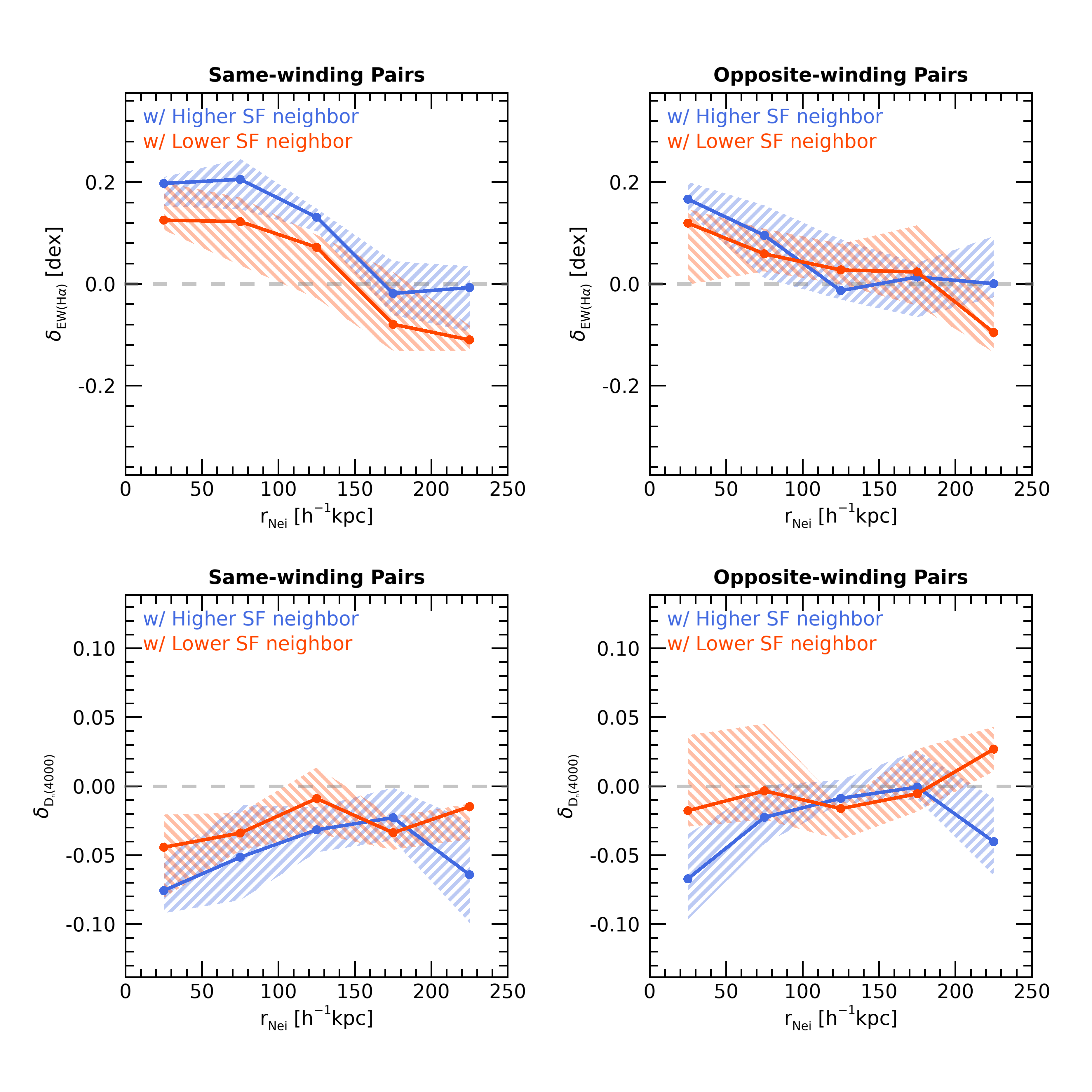}
    \caption{\z{
    DESI fiber diagnostic residuals relative to aperture-matched isolated controls as a function of projected pair separation. 
    Columns show same-winding (left) and opposite-winding (right) targets; rows show $\delta_{\rm EW(H\alpha)}$ (upper, in dex) and $\delta_{D_n(4000)}$ (lower, dimensionless). 
    Blue and red curves identify higher-SF and lower-SF companions. 
    The $\delta_{\rm EW(H\alpha)}$ is the target's logarithmic $\rm EW(H\alpha)$ minus the median logarithmic $\rm EW(H\alpha)$ of its eligible controls; the break-index residual is the corresponding direct difference. 
    Controls retain the redshift, stellar mass, and local density matching, with the additional aperture criterion $|\log(R_{\mathrm c}/R_{\mathrm t})|<0.1$, where $R$ is the angular half-light radius. 
    Points show median residuals in five $50\,\kpc$ separation bins, and shaded bands give the pointwise $16^{\rm th}$--$84^{\rm th}$ percentile pair bootstrap intervals with control baselines fixed. 
    The dashed horizontal lines mark equality with the control reference. 
    }}
    \label{fig:EW_DN}
\end{figure*}

\z{
We next examine whether the sSFR trends are accompanied by changes in $\rm H \alpha$ emission relative to the stellar continuum and in the $4000\,\AA$ break. 
Figure~\ref{fig:EW_DN} compares the fiber residuals from aperture-matched isolated controls as a function of projected pair separation. 
The diagnostic selections retain 702 $\mathrm{EW}(\rm H \alpha)$ measurements and 892 $D_n(4000)$ measurements. 
These provide complementary tests of the SF response within the regions sampled by the DESI fibers. 
}

\z{
Same-winding galaxies show an overall increase in $\delta_{\mathrm{EW}(\rm H \alpha)}$ toward smaller separations. 
At $r_{\rm Nei}\,<50\,\kpc$, the residuals are approximately $0.20^{+0.03}_{-0.05}$ dex with higher-SF companions and $0.13^{+0.06}_{-0.05}$ dex with lower-SF companions. 
These correspond to $\mathrm{EW}(\rm H \alpha)$ values about 1.6 and 1.35 times their respective control reference levels. 
The point estimates remain positive through the $100$--$150\,\kpc$ interval, with larger offsets for the higher-SF companion subsample. 
At wider separations, the higher-SF companion measurements approach zero, while those with lower-SF companions become negative. 
Thus, the enhanced sSFR of close same-winding systems is accompanied by stronger $\rm H \alpha$ emission relative to the continuum in the fiber-covered region. 
}

\z{
Opposite-winding galaxies also show positive closest-bin $\mathrm{EW}(\rm H \alpha)$ residuals, approximately $0.17^{+0.03}_{-0.03}$ dex with higher-SF companions and $0.12^{+0.04}_{-0.12}$ dex with lower-SF companions. 
Their offsets generally lie closer to zero at intermediate separations. 
The closest-bin estimates are positive in all four subsamples, although the opposite/lower uncertainty range reaches zero. 
In particular, the lower-SF companion subsamples have nearly identical close-bin $\mathrm{EW}(\rm H \alpha)$ offsets in the two winding classes, approximately $0.13$ and $0.12$ dex. 
The winding contrast in $Q(\rm sSFR)$ is therefore not reproduced with the same amplitude in fiber $\mathrm{EW}(\rm H \alpha)$. 
}

\z{
The $D_n(4000)$ residuals show a different dependence on winding and companion's SF activity. 
For the same-winding class, the closest-bin offsets are approximately $-0.075^{+0.040}_{-0.015}$ with higher-SF companions and $-0.045^{+0.025}_{-0.035}$ with lower-SF companions. 
Both subsamples have weaker breaks than their matched controls at small separation, and their residuals become less negative toward $100$--$150\,\kpc$. 
The combination of positive $\mathrm{EW}(\rm H \alpha)$ and negative break-index residuals is consistent with a larger contribution from recently formed stars to the observed spectra. 
}

\z{
Opposite-winding galaxies with higher-SF companions likewise have a substantial negative closest-bin break residual, approximately $-0.067^{+0.032}_{-0.028}$, comparable to that of the same-winding higher-SF subsample. 
By contrast, opposite-winding galaxies with lower-SF companions have a much smaller offset, approximately $-0.018^{+0.053}_{-0.010}$, consistent with zero. 
Their point estimates remain between approximately $-0.02$ and zero across the inner four separation intervals, before becoming positive at approximately $0.03$ in the outermost bin. 
Among galaxies with lower-SF companions, the winding difference is consequently more apparent in the break-index residuals than in the closest-bin $\mathrm{EW}(\rm H \alpha)$ residuals. 
}

\z{
The break-index trends are not strictly monotonic.
Both higher-SF companion subsamples show negative offsets in the outermost interval, and the uncertainty bands overlap over parts of the separation range. 
Figure~\ref{fig:EW_DN} therefore supports a close-to-intermediate separation contrast without establishing a single inward slope or a significant difference between the winding classes. 
The comparable closest-bin break residuals of the two higher-SF companion subsamples also show that opposite winding does not generally imply a weak stellar population response. 
}

\z{
The opposite/lower subsample illustrates why the diagnostics need not track one another directly. 
$\rm H \alpha$ emission can respond to a relatively small population of very young stars, while the optical continuum remains strongly influenced by the pre-existing stellar population. 
The $4000\,\AA$ break also depends on metallicity, so its residual cannot be interpreted as a unique age difference (\citealt{2003MNRAS.341...33K}; \citealt{2003MNRAS.344.1000B}).
Positive $\mathrm{EW}(\rm H \alpha)$ can therefore coexist with little change in the break strength. 
Aperture weighting and the different diagnostic selections can further affect the comparison with $Q(\rm sSFR)$. 
The observed combination is consistent with enhanced recent line emission accompanied by only a modest change in the continuum-weighted stellar population. 
Its spatial extent and temporal evolution require information beyond these fiber measurements. 
}

\subsection{Resolved SF Diagnostics in the MaNGA Subsample}
\label{subsec:manga_resolved}

\z{
Whereas the preceding analysis compares the full pair sample with matched isolated controls as a function of projected pair separation, we now examine the inner-to-outer spatial distribution of diagnostics within 17 individual MaNGA-matched galaxies as a function of normalized galactocentric radius, $R/R_e$.  
The central regions are of particular interest because interaction-induced stellar perturbations can exert gravitational torques on cold gas and drive inflows toward the inner disk, potentially concentrating SF there (\citealt{1996ApJ...464..641M}; \citealt{2021MNRAS.503.3113M}).
Figures~\ref{fig:manga_map1}--\ref{fig:manga_map4} show the images, diagnostic maps, and radial profiles for the same-winding/lower-SF, same-winding/higher-SF, opposite-winding/lower-SF and opposite-winding/higher-SF groups, containing 4, 4, 6, and 3 observed members, respectively. 
}

\z{
Figure~\ref{fig:all_manga} compares the individual residual profiles relative to each galaxy's measured reference near $R_e$. 
The joint radial behavior of $\mathrm{EW}(\rm H \alpha)$ and $D_n(4000)$ provides distinguishable differences in recent line emission from the contribution of older stellar populations (\citealt{2015ApJ...804..125L}; \citealt{2018ApJ...856..137W}). 
A positive $\Delta \log\,\rm EW(H \alpha)$ indicates stronger line emission relative to the stellar continuum than near $R_e$, while a positive $\Delta D_n(4000)$ is consistent with an older central stellar population, although metallicity also affects the break strength (\citealt{2003MNRAS.344.1000B}).
Likewise, a positive $\Delta[12+\log(\rm O/H)]$ denotes a higher N2-based abundance than in the reference annulus. 
These profiles measure internal radial contrasts, rather than offsets from isolated galaxies. 
}

\z{
All four same-winding galaxies with lower-SF companions have negative innermost $\mathrm{EW}(\rm H \alpha)$ residuals and positive innermost $D_n(4000)$ residuals. 
The approximate central contrasts span $-0.4$ to $-0.2$ dex in $\mathrm{EW}(\rm H \alpha)$ and $0.09$ to $0.20$ in $D_n(4000)$.
Their centers therefore have weaker $\rm H \alpha$ emission relative to the continuum and larger continuum breaks than the surrounding disk near $R_e$. 
This combination is consistent with a smaller relative contribution from recent SF, including a stronger contribution from older central stars to the continuum. 
The profiles are not uniformly depressed throughout the inner disk: 8337-12702 shows positive $\mathrm{EW}(\rm H \alpha)$ residuals at intermediate radii, illustrating that a central depression can coexist with stronger relative line emission farther out. 
}

\z{
The same-winding galaxies with higher-SF companions show more varied central behavior. 
Both 11004-12701 and 11835-6101 have positive innermost $\mathrm{EW}(\rm H \alpha)$ residuals, accompanied by nearly flat or negative central $D_n(4000)$ contrasts. 
Galaxy 8327-12703 has a small positive innermost $\mathrm{EW}(\rm H \alpha)$ residual but a positive break-index contrast, whereas 11838-3702 has negative central $\mathrm{EW}(\rm H \alpha)$ and positive central $D_n(4000)$. 
Compared with the lower-SF companion group, these galaxies show less uniform central $\mathrm{EW}(\rm H \alpha)$ depression and generally smaller central break-index contrasts. 
Several therefore have diagnostic patterns consistent with a greater contribution from recent SF in their inner regions. 
}

\z{
The opposite-winding galaxies also show a contrast with companion SF activity. 
All six members with lower-SF companions have negative innermost $\mathrm{EW}(\rm H \alpha)$ residuals, approximately $-0.25$ to $-0.10$ dex, and positive central $D_n(4000)$ residuals of approximately $0.05$ to $0.10$. 
The same combination occurs in both lower-SF companion groups and is therefore not unique to opposite-winding.
By contrast, all three opposite-winding members with higher-SF companions have positive innermost $\mathrm{EW}(\rm H \alpha)$ residuals, approximately $0.10$ to $0.30$ dex. 
Their central $D_n(4000)$ residuals are negative in 11004-9101 and 12772-6101 and nearly flat in 8081-3704. 
Opposite-winding systems can thus exhibit centrally elevated recent-SF diagnostics, despite the weaker close-pair sSFR enhancement measured for the opposite/lower population in the larger sample. 
}

\z{
The N2-based abundance profiles show a less distinct separation among the four groups. 
Positive inner residuals and outward declines are common, although several galaxies have nearly flat or slightly negative innermost contrasts. 
The profiles therefore generally retain higher inferred abundances inside $R_e$, with substantial variation among individual objects. 
Such internal ordering does not establish whether interaction-induced dilution has occurred: a galaxy could have a lower central abundance than an isolated counterpart while remaining more enriched at its center than near its own $R_e$. 
Without a matched isolated IFU sample, these profiles cannot distinguish dilution from enrichment or identify a common abundance response associated with either winding class. 
}

\z{
Within this small subset, companion SF activity provides the clearest descriptive division in the central $\mathrm{EW}(\rm H \alpha)$ and break-index patterns. 
Both lower-SF companion groups consistently show central $\mathrm{EW}(\rm H \alpha)$ depression and larger central $D_n(4000)$, whereas the higher-SF groups include centrally elevated $\mathrm{EW}(\rm H \alpha)$ and weaker or reversed break-index contrasts. 
These observations add spatial context to the DESI results, but do not independently establish a population-level ordering between winding classes. 
The control-relative and internal comparisons also have different baselines: enhanced SF relative to isolated controls can coexist with lower central $\mathrm{EW}(\rm H \alpha)$ than in the same galaxy's surrounding disk. 
The MaNGA profiles reveal this diversity without requiring that every interaction response appear as a central $\mathrm{EW}(\rm H \alpha)$ excess. 
}

\section{Discussion}
\label{sec:disk}

The main result of this study is \z{an association between} interaction-driven SF enhancement and the relative apparent \z{winding sense} of the two disks. 
\z{The contrast is clearest at small projected separations, where same-winding systems have larger measured $Q(\rm sSFR)$ than opposite-winding systems within both companion-SF classes, although the subclass uncertainty intervals overlap. 
The weakest close-pair response occurs in opposite-winding systems with lower-SF companions. 
Their DESI fiber $D_n(4000)$ values also remain close to those of matched isolated controls, while their positive $\mathrm{EW}(\rm H \alpha)$ residuals show that the weak sSFR enhancement does not extend uniformly across all diagnostics.
}

\z{
The 17 MaNGA observations add spatial context to these comparisons. 
In both winding classes, galaxies with lower-SF companions have centrally depressed $\mathrm{EW}(\rm H \alpha)$ and positive $D_n(4000)$ contrasts relative to their own disks near $R_e$. 
The higher-SF companion groups include centrally elevated $\mathrm{EW}(\rm H \alpha)$ and weaker or reversed break-index contrasts, whereas the N2-based abundance profiles show less separation among the groups. 
These internal profiles associate companion activity with different central diagnostic patterns in the observed galaxies, without independently establishing a population-level ordering between winding classes.}
In this sense, the same-winding/opposite-winding distinction complements the structural dependencies highlighted by the \emph{Living with Neighbors} series, including spin--spin alignment (\citealt{2024ApJ...963..141Z}) and bar-driven inflows (\citealt{2025ApJ...994..269Z}). 
We summarize these possible \z{dependencies} schematically as 
\begin{equation} 
\label{eq:q} 
Q(\mathrm{sSFR}) =
f(r_{\mathrm{Nei}},\,\mathrm{SF}_{\mathrm{Nei}},\,\mathrm{spin},\,\mathrm{bar},\,\mathbf{chirality},\,\cdots)\, . 
\end{equation}
\z{This expression outlines a physical framework rather than a fitted multi-variable model; the listed quantities may be coupled, and their individual contributions are not separated by the present analysis.}

\subsection{Apparent Chirality as a Statistical Spin Proxy}
\label{subsec:chirality_proxy}

\z{
Apparent spiral-arm winding provides limited but physically useful information about disk orientation. 
Under the trailing-arm assumption, it identifies the sign of the line-of-sight component of a galaxy's spin (\citealt{2009MNRAS.392.1225S}; \citealt{2019ApJ...886..133I}).
Same-winding and opposite-winding systems therefore distinguish matching and opposing projected spin parities, while allowing a range of three-dimensional configurations within each class. 
This information has been used in imaging studies of galaxy spin statistics (\citealt{2008MNRAS.388.1686L}; \citealt{2009MNRAS.392.1225S}).
Here, its value is to test whether an observable, spin-related property of the two disks is associated with their SF response. 
}

\z{
Recovering the full directed spin requires additional geometric constraints. 
Photometric inclination and PA constrain the projected disk geometry under the adopted disk approximation, but leave the near--far side unresolved. 
Dust-lane asymmetries and differential reddening can help distinguish the two sides (\citealt{2024PASJ...76..989I}; \citealt{2025MNRAS.540.1277S}), while resolved velocity fields constrain the direction of rotation (\citealt{2021MNRAS.504.4626K}).
Our nearly face-on selection facilitates arm tracing, but the small projected rotation amplitude and weak near--far side indicators can make such reconstructions difficult. 
We consequently retain the winding information without assigning a unique three-dimensional spin vector to each galaxy. 
}

\z{
The tests in Section~\ref{sec:projection} address specific geometric and measurement biases. 
We find no detectable inclination or PA difference between individual CW and CCW galaxies and no clear difference in reconstructed folded disk-axis alignment between the two pair classes. 
The PA-shuffled comparison also reproduces the broad shape of the folded-alignment distributions, indicating that the selected viewing geometries and reconstruction can account for that shape. 
These results support the winding comparison within the selected sample, but do not remove the geometric ambiguities. 
In particular, $|\cos\xi|$ is unchanged when either disk normal is reversed and therefore cannot distinguish parallel from antiparallel directed spins. 
Similar folded-axis distributions can coexist with different projected spin parities. 
The reflection test checks measurement reproducibility rather than absolute classification accuracy. 
Although the same quality criteria are applied to both winding classes, residual differences in arm visibility or classification confidence could still contribute to the observed SF contrast.
}

\z{
Spin--orbit coupling provides a physical motivation for considering orientation-dependent interaction responses. 
In IllustrisTNG, \citet{2021ApJ...909...34M} found a preference for prograde configurations that strengthens toward closer neighbors and with longer association with the same companion, with the strongest alignment in the gas. 
Dark matter halo pairs also show spin--orbit alignment (\citealt{2021ApJ...914...86A}).
These findings establish that interaction geometry need not be randomly distributed, but do not determine the prograde fractions of our observed winding classes. 
Prograde and retrograde describe a disk spin relative to the orbital angular momentum, which we do not measure. 
Even two mutually aligned disk spins could both be prograde or both be retrograde relative to their common orbit. 
Apparent winding therefore cannot by itself identify the tidal coupling experienced by either member. 
}

\z{
The observed spiral pattern can also evolve during an encounter. 
Simulations show changes in arm strength, pitch, and pattern speed as tidal structures develop and wind up (\citealt{2010MNRAS.403..625D}; \citealt{2018MNRAS.474.5645P}; \citealt{2025A&A...702A.223B}).
Cosmological simulations further show that the dynamical character of spiral structure can change within an individual galaxy on sub-Gyr timescales (\citealt{2026MNRAS.548ag774G}). 
Such evolution affects which structures can be traced, but does not necessarily reverse their winding sense: arms can change pitch, fade, or regenerate while remaining trailing. 
}

\z{
A change in the measured winding sign must therefore be distinguished from ordinary pattern evolution. 
Leading-arm candidates have been reported in interacting systems (\citealt{2008ApJ...689L..37V}), and \citet{2022MNRAS.509..685L} demonstrated trailing--leading--trailing evolution in a barred disk embedded in a counter-rotating halo. 
This specialized model illustrates how the apparent pattern can reverse without requiring reversal of the stellar disk's net spin; it does not establish how frequently such transitions occur in spiral--spiral pairs. 
Alternatively, for a coherent disk whose arms remain trailing, continuous reorientation that reverses its line-of-sight spin component would carry the disk through an edge-on view, outside our nearly face-on selection. 
Orbital motion alone does not require a winding reversal, and sufficiently disturbed arms may instead become unclassifiable. 
}

\z{
Our winding classes consequently describe morphology-defined populations at the observation epoch, rather than fixed categories throughout an interaction. 
Requiring identifiable arms in both members excludes heavily disrupted systems and can select particular encounter geometries or stages, since tidal morphology depends on both orientation and phase (\citealt{1972ApJ...178..623T}; \citealt{2010MNRAS.403..625D}; \citealt{2018MNRAS.474.5645P}). 
Applying common selection criteria does not ensure that the two classes represent the same distribution of interaction stages. 
The observed SF contrast may therefore reflect differences in the response at a given stage, differences in the stages sampled, or both. 
Calibrating these contributions requires simulated encounters observed across multiple epochs and viewing directions, with the same imaging and arm-selection criteria applied. 
Within the present data, we interpret the winding dependence as an association within the selected spiral-pair population, without assuming conserved class membership or a unique spin--orbit configuration. 
}

\subsection{\z{Companion SF as a Conditional Property of the Pair}}

\z{
The common isolated-control reference places targets and companions on the same mass-dependent SF baseline without imposing equal numbers in the two companion classes. 
Over the full separation range, same-winding systems contain 333 entries with higher-SF companions and 239 with lower-SF companions, giving a higher-SF fraction of $58.2\%$. 
The corresponding counts for opposite-winding systems are 299 and 262, or $53.3\%$. 
Higher-SF companions therefore constitute the relatively larger fraction in both winding classes, with a greater imbalance in same-winding systems. 
Because the reference is not a median boundary, a higher-SF fraction above $50\%$ alone does not by itself establish an excess relative to isolated controls.
}

\z{
A response involving both galaxies offers one possible explanation for the larger higher-SF fraction in same-winding systems. 
The companion is also subject to the encounter, and its SF can increase together with that of the target. 
Correlated control-relative SF enhancements have been observed within galaxy pairs (\citealt{2012MNRAS.426..549S}).
A stronger or more sustained response involving both members could move more companions above the isolated reference, qualitatively consistent with the stronger close-pair enhancement in the same-winding population. 
}

\z{
Comparisons with previous studies also require accounting for differences in sample selection and the definition of companion activity. 
\citet{2019ApJ...882...14M} found enhanced SF with star-forming companions and a reduced star-forming fraction with quiescent companions. 
\citet{2023MNRAS.522.5107B} found increasing sSFR toward close separations for currently star-forming hosts with either companion type, while emphasizing the importance of host and control selection. 
Our higher/lower division instead compares relative activity within a spiral--spiral population. 
It excludes elliptical companions and does not explicitly isolate a quenched population. 
The contrast between the two companion classes may therefore be weaker than in samples spanning a broader range of companion properties. 
Companion SF remains an informative descriptor of the pair, but neither category directly identifies the available gas reservoir or establishes which galaxy supplies material to the other. 
}

\subsection{\z{Separation dependence and the response of the gas}}

\z{
Figure~\ref{fig:color_contour} suggests that the SF response depends differently on proximity and companion activity in the two winding populations. 
Same-winding systems show increasing enhancement toward small separations across a broad range of companion SF, whereas the opposite-winding distribution varies more strongly with companion activity. 
A possible interpretation is that proximity more consistently promotes gas redistribution or compression in the same-winding population, while the response in opposite-winding systems depends more strongly on the gas conditions associated with the pair's SF state. 
These patterns motivate considering how an encounter acts on the available gas. 
}

\z{
For a consistently defined gas phase and aperture, sSFR is the product of the gas-to-stellar mass ratio, $M_{\rm gas}/M_{\star}$, and the SF efficiency, $\mathrm{SFR}/M_{\rm gas}$. 
Enhancement can therefore involve more gas per unit stellar mass, more efficient conversion of gas into stars, or both. 
Tidal perturbations can excite non-axisymmetric stellar structures that remove angular momentum from the gas and drive inflows (\citealt{1996ApJ...464..641M}).
Such redistribution can increase the central gas supply without increasing the total reservoir of the galaxy. 
Fragmentation and compressive turbulence can also increase the fraction of dense gas available for SF (\citealt{2010ApJ...720L.149T}; \citealt{2014MNRAS.442L..33R}).
Gravitational forcing and hydrodynamical responses are thus coupled: a separation-dependent enhancement need not arise from either process alone. 
}

\z{
Resolved gas observations demonstrate that these contributions vary substantially among interacting galaxies. 
Using ALMaQUEST molecular-gas measurements, \citet{2022MNRAS.516.1462T} found that enhanced gas content, increased SF efficiency, or a combination of both can dominate, with further variation within individual galaxies. 
The FIRE-2 simulations of \citet{2021MNRAS.503.3113M} similarly produce both fuel- and efficiency-driven central enhancement. 
They also show that a substantial cold-dense nuclear reservoir can coexist with suppressed SF when its conversion efficiency is reduced. 
Gas accumulation therefore does not guarantee a proportional SF increase; the density structure and dynamical state of that gas also matter. 
}

\z{
The response evolves around pericentric passage. 
In IllustrisTNG, \citet{2025MNRAS.537..915F} found increases in both gas content and SF efficiency within the stellar half-mass radius, with efficiency making the larger contribution to the peak central enhancement. 
Their efficiency is defined using total hydrogen gas and includes both assembling star-forming gas and converting it into stars. 
The central sSFR peaked approximately $0.1$ Gyr after pericenter, illustrating that SF need not track the instantaneous tidal forcing. 
A projected-separation bin can consequently contain galaxies approaching a close passage and others whose gas is still responding after that passage. 
Differences in the strength and persistence of these responses can change the observed separation dependence. 
}

\z{
Recent COLIBRE simulations likewise find preferential central enhancement, with its amplitude depending on stellar mass and pair mass ratio (\citealt{2026arXiv260812132V}).
The observed winding trends can therefore be understood within a framework in which encounter strength, internal disk structure, and the amount and state of the gas jointly determine the SF response. 
The stronger separation dependence in same-winding systems is consistent with a stronger average response of their available gas, while the opposite-winding pattern motivates examining more closely how that response changes with companion activity. 
}

\subsection{\z{The Weak Response in Opposite-winding Systems with Lower-SF Companions}}

\z{
The most distinctive close-pair result is the weak enhancement in opposite-winding galaxies with lower-SF companions. 
Their innermost estimate is $Q(\rm sSFR)\,\simeq\,1.2$, with an uncertainty interval including unity, compared with approximately 1.8 for opposite-winding galaxies with higher-SF companions. 
Same-winding galaxies with lower-SF companions remain substantially enhanced, at approximately 2.1. 
The weak signal therefore occurs in a particular combination of winding configuration and companion activity, rather than being shared by both lower-SF companion populations. 
}

\z{
One possible explanation is that unfavorable gas conditions become especially important when an encounter produces relatively weak or short-lived compression and inflow. 
A substantial SF increase requires enough gas to reach a dense, self-gravitating state; the presence of gas alone is insufficient. 
Interaction-induced compression can increase this dense-gas fraction, while gas that remains diffuse or dynamically supported contributes less effectively to SF (\citealt{2014MNRAS.442L..33R}; \citealt{2021MNRAS.503.3113M}).
If the winding classes differ in their tidal coupling or response times, systems with less available cold gas could respond differently even at similar separations. 
In this interpretation, the opposite/lower population contains more encounters in which the perturbation fails to produce a sustained increase in star-forming gas. 
}

\z{
A higher-SF companion could instead identify systems with more favorable gas conditions in both members or a recent joint SF episode. 
Where extended gaseous components interact, shocks and dissipation can provide additional compression, increasing the amount of gas able to form stars. 
Such processes offer a route to enhancement even when the stellar tidal response is comparatively weak. 
The positive signal in the opposite/higher population demonstrates that opposite-winding itself does not preclude an effective SF response. 
The contrast with the opposite/lower population is therefore consistent with a dependence on how the encounter processes the available gas, rather than simply on whether a companion is present. 
}

\z{
Gas retention and replenishment may further influence this balance. 
In FEASTS, \citet{2025MNRAS.538..327W} found that greater HI disturbance in secondary galaxies is associated with lower HI content and reduced SF, consistent with gas removal outweighing compression and inflow. 
Conversely, \citet{2022MNRAS.509.2720S} showed that CGM accretion can contribute substantially to SF during simulated major mergers. 
An active companion need not therefore be the direct donor: the target's existing disk gas, surrounding reservoir, and material exchanged during the encounter are all possible fuel sources. 
The weak opposite/lower response may reflect inadequate replenishment, displacement of gas outside the star-forming disk, inefficient conversion, or a combination of these processes. 
Resolved HI and CO measurements of both members would distinguish reduced gas content from displaced gas or a molecular reservoir with a longer depletion time. 
}

\subsection{\z{Comparison with the Tidal-tail-selected Sample}}

\z{
\citet{2014MNRAS.438.1784M} compared spiral--spiral pairs with tidal tails at projected separations $r_{\rm Nei}\,<50\,\kpc$. 
Their co-rotating and counter-rotating categories correspond to same and opposing apparent spiral-arm winding, respectively. 
Among non-AGN galaxies, they found higher sSFRs and younger stellar populations in counter-rotating systems, with a stronger contrast at $r_{\rm Nei}\,<12\,\kpc$. 
In this closer subset, the fraction with $\log[\rm sSFR/yr^{-1}]\,>\,-10$ was $(72.2\,\pm\,5)\%$ for counter-rotating galaxies, compared with $(57.3\,\pm\,3.8)\%$ for co-rotating galaxies. 
This ordering differs from the larger close-separation enhancement measured in our same-winding population. 
}

\z{
Several distinctions are important for interpreting this difference. 
Both studies require recognizable spiral patterns, but the sample of \citet{2014MNRAS.438.1784M} additionally requires visible tidal tails. 
Our sample does not impose this tidal-feature criterion and extends to $250\,\kpc$. 
Moreover, our closest separation interval covers $r_{\rm Nei}\,<\,50\,\kpc$ and does not separately resolve the $12\,\kpc$ scale at which their contrast is strongest. 
Their winding comparison concerns the sSFR and stellar population distributions within the selected pairs, whereas ours measures enhancement relative to matched isolated controls. 
A higher observed sSFR in one group does not necessarily mean that the group has a larger sSFR enhancement relative to isolated controls. 
}

\z{
The morphological selection can also change which phases of an encounter contribute to the comparison. 
In merger simulations, the visibility of disturbances depends on viewing geometry, orbital parameters, gas content, and interaction stage. 
\citet{2008MNRAS.391.1137L} found that enhanced SF can peak after, and persist longer than, the strongest morphological disturbances. 
Using mock observations from IllustrisTNG, \citet{2020MNRAS.492.2075B} likewise found that visually identified interactions preferentially select more recent close passages and more massive systems. 
\citet{2021MNRAS.503.3113M} specifically noted that a tidal tail requirement can favor an early portion of the interaction in their simulations. 
These results provide a physical basis for expecting different SF distributions from tidal tail and clear arm selections, even when both use apparent winding. 
}

\z{
Companion's SF activity provides a further distinction. 
Our weakest close-separation response occurs specifically in opposite-winding systems with lower-SF companions; opposite-winding systems with higher-SF companions still show enhancement. 
The companion-SF composition can therefore affect a comparison that combines these populations. 
The difference may reflect the samples' different morphological selections, separation ranges, and companion-SF distributions, although the contribution of each factor is unclear. 
A direct comparison would apply the same-winding measurements, isolated-control baseline, and companion-SF classification to both samples over a common separation range. 
}

\section{SUMMARY}
\label{sec:sum}

In this paper, \z{we have examined how interaction-associated SF in nearly face-on spiral--spiral pairs varies with the relative apparent winding sense of the two disks. 
We measure winding from star-masked, deprojected DESI-LS images and compare targets with isolated controls matched in redshift, stellar mass, and local density. 
Reflection screening leaves 1125 physical pairs containing 2250 galaxies; the matched SF analysis contains 1133 target entries, comprising 572 in same-winding systems and 561 in opposite-winding systems. 
We define companion activity relative to a common isolated-control mass--sSFR relation and quantify target enhancement as $Q(\mathrm{sSFR})=\mathrm{sSFR}_{\mathrm{target}}/\mathrm{sSFR}_{\mathrm{control}}$.
}

Our main results are as follows.

\begin{enumerate}

\item
\z{
Targets with relatively higher-SF companions are shifted toward positive offsets from the isolated reference in both winding classes. 
Opposite-winding targets with lower-SF companions instead have a residual distribution broadly similar to their matched controls. 
The higher-SF companion fraction is $58.2\%$ in same-winding systems and $53.3\%$ in opposite-winding systems. 
It is consistent with a stronger joint response in same-winding systems, although companion activity can itself be an outcome of the encounter. 
}

\item 
\z{
The winding contrast is clearest at $r_{\rm Nei}\,<50\,\kpc$. 
The median enhancements are approximately $2.45^{+0.22}_{-0.15}$ for same-winding systems and $1.66^{+0.23}_{-0.27}$ for opposite-winding systems. 
Both same-winding companion classes remain enhanced, reaching approximately $2.63^{+0.23}_{-0.34}$ with higher-SF companions and $2.11^{+1.07}_{-0.34}$ with lower-SF companions. 
Opposite-winding systems reach approximately $1.81^{+0.23}_{-0.27}$ with higher-SF companions, but only $1.17^{+1.35}_{-0.42}$ with lower-SF companions. 
The opposite/lower subclass has the weakest close-bin estimate, but its broad interval includes both unity and appreciable enhancement. 
The same qualitative ordering is present among primary and secondary members in the close-pair subset, although the rank-separated uncertainties remain broad.
}

\item 
\z{
Same-winding systems show an overall increase in enhancement toward smaller separations across a broad range of companion activity. 
The opposite-winding systems' distribution varies more clearly with companion's SF activity. 
Both full-class enhancement profiles approach unity at the largest separations. 
The apparent decline of the opposite/lower profile from $50$--$100\,\kpc$ to the closest bin remains tentative. 
}

\item 
\z{
The DESI fiber diagnostics show that the weak opposite/lower sSFR response does not extend uniformly across the spectroscopic indicators. 
All four subclasses have positive closest-bin $\mathrm{EW}(\rm H \alpha)$ residual estimates. 
The lower-SF companion groups have similar $\mathrm{EW}(\rm H \alpha)$ offsets in the two winding classes, approximately $0.13$ and $0.12$ dex. 
The opposite/lower $D_n(4000)$ residual remains comparatively close to zero. 
Recent line emission can therefore coexist with a comparatively small change in the continuum-weighted stellar population. 
}

\item 
\z{
The 17 MaNGA-matched observations provide spatial context through individual profiles relative to each galaxy's own disk near $R_e$.
All ten observed members with lower-SF companions have negative central $\mathrm{EW}(\rm H \alpha)$ residuals and positive central $D_n(4000)$ contrasts. 
The higher-SF groups include centrally elevated $\mathrm{EW}(\rm H \alpha)$ in both winding classes, including all three opposite-winding examples. 
The N2-based abundance profiles distinguish the groups less clearly. 
These internal contrasts neither establish a population-level winding ordering nor determine metallicity dilution relative to isolated galaxies. 
}

\end{enumerate}

\z{
The larger close-separation enhancement measured in our same-winding population contrasts with the higher sSFRs reported for counter-rotating galaxies in the tidal tail-selected non-AGN sample of \citet{2014MNRAS.438.1784M}.
Differences in morphological selection, separation range, and companion-SF composition may contribute to these contrasting orderings. 
Their relative contributions remain unresolved, since the two studies compare differently selected populations and measure different aspects of their SF activity. 
}

\z{
Taken together, these results extend the \emph{Living with Neighbors} framework by linking relative apparent winding to the SF response conditional on companion activity, complementing previous comparisons of disk alignment and bar structure. 
The substantial enhancement in both same-winding companion classes, together with the weak close-bin estimate in the opposite/lower subclass, motivates considering encounter-driven gas processing and gas conditions jointly. 
The observed patterns are consistent with SF depending on how effectively an encounter redistributes and compresses gas, as well as on the amount and physical state of the gas available to form stars. 
}

\z{
Apparent winding does not determine the three-dimensional spin--orbit configuration, and the observed companion SF state does not establish gas transfer. 
The small MaNGA subset provides spatial context through internal radial contrasts, while a population-level resolved comparison requires larger samples with matched isolated controls. 
Resolved kinematics, HI and molecular gas maps, and simulated encounters subjected to the same imaging and arm-selection criteria would help distinguish gas availability, redistribution, and conversion efficiency. 
Within this scope, apparent spiral winding offers a practical survey-scale observable for testing how disk configuration and companion activity are associated with interaction-driven SF. 
}

\begin{acknowledgments}
This work was supported by the faculty research fund of Sejong University in 2025.
S.-J.Y. acknowledges support from the Mid-career Researcher Programs (RS-2024-00344283) through the NRF of Korea funded by the Ministry of Science and ICT and the Basic Science Research Program (RS-2022-NR070872, RS-2022-NR070525) through the NRF of Korea funded by the Ministry of Education.
The data in this paper are the result of the efforts of the Galaxy Zoo volunteers, without whom none of this work would be possible. Their efforts are individually acknowledged at \url{http://authors.galaxyzoo.org}.

Funding for the Sloan Digital Sky Survey IV has been provided by the Alfred P. Sloan Foundation, the U.S. Department of Energy Office of Science, and the Participating Institutions.
SDSS-IV acknowledges support and resources from the Center for High Performance Computing  at the University of Utah. The SDSS website is \url{http://www.sdss4.org}.

SDSS is managed by the Astrophysical Research Consortium for the Participating Institutions of the SDSS Collaboration, including Caltech, The Carnegie Institution for Science, Chilean National Time Allocation Committee (CNTAC) ratified researchers, The Flatiron Institute, the Gotham Participation Group, Harvard University, Heidelberg University, The Johns Hopkins University, L'Ecole polytechnique f\'{e}d\'{e}rale de Lausanne (EPFL), Leibniz-Institut f\"{u}r Astrophysik Potsdam (AIP), Max-Planck-Institut f\"{u}r Astronomie (MPIA Heidelberg), Max-Planck-Institut f\"{u}r Extraterrestrische Physik (MPE), Nanjing University, National Astronomical Observatories of China (NAOC), New Mexico State University, The Ohio State University, Pennsylvania State University, Smithsonian Astrophysical Observatory, Space Telescope Science Institute (STScI), the Stellar Astrophysics Participation Group, Universidad Nacional Aut\'{o}noma de M\'{e}xico, University of Arizona, University of Colorado Boulder, University of Illinois at Urbana-Champaign, University of Toronto, University of Utah, University of Virginia, Yale University, and Yunnan University.
The Legacy Surveys consist of three individual and complementary projects: the Dark Energy Camera Legacy Survey (DECaLS; Proposal ID \#2014B-0404; PIs: David Schlegel and Arjun Dey), the Beijing-Arizona Sky Survey (BASS; NOAO Prop. ID \#2015A-0801; PIs: Zhou Xu and Xiaohui Fan), and the Mayall z-band Legacy Survey (MzLS; Prop. ID \#2016A-0453; PI: Arjun Dey). DECaLS, BASS and MzLS together include data obtained, respectively, at the Blanco telescope, Cerro Tololo Inter-American Observatory, NSF’s NOIRLab; the Bok telescope, Steward Observatory, University of Arizona; and the Mayall telescope, Kitt Peak National Observatory, NOIRLab. Pipeline processing and analyses of the data were supported by NOIRLab and the Lawrence Berkeley National Laboratory (LBNL). The Legacy Surveys project is honored to be permitted to conduct astronomical research on Iolkam Du’ag (Kitt Peak), a mountain with particular significance to the Tohono O’odham Nation.
NOIRLab is operated by the Association of Universities for Research in Astronomy (AURA) under a cooperative agreement with the National Science Foundation. LBNL is managed by the Regents of the University of California under contract to the U.S. Department of Energy.
This project used data obtained with the Dark Energy Camera (DECam), which was constructed by the Dark Energy Survey (DES) collaboration. Funding for the DES Projects has been provided by the U.S. Department of Energy, the U.S. National Science Foundation, the Ministry of Science and Education of Spain, the Science and Technology Facilities Council of the United Kingdom, the Higher Education Funding Council for England, the National Center for Supercomputing Applications at the University of Illinois at Urbana-Champaign, the Kavli Institute of Cosmological Physics at the University of Chicago, the Center for Cosmology and Astro-Particle Physics at the Ohio State University, the Mitchell Institute for Fundamental Physics and Astronomy at Texas A\&M University, Financiadora de Estudos e Projetos, Fundacao Carlos Chagas Filho de Amparo a Pesquisa do Estado do Rio de Janeiro, Conselho Nacional de Desenvolvimento Cientifico e Tecnologico and the Ministerio da Ciencia, Tecnologia e Inovacao, the Deutsche Forschungsgemeinschaft and the Collaborating Institutions in the Dark Energy Survey. The Collaborating Institutions are Argonne National Laboratory, the University of California at Santa Cruz, the University of Cambridge, Centro de Investigaciones Energeticas, Medioambientales y Tecnologicas-Madrid, the University of Chicago, University College London, the DES-Brazil Consortium, the University of Edinburgh, the Eidgenossische Technische Hochschule (ETH) Zurich, Fermi National Accelerator Laboratory, the University of Illinois at Urbana-Champaign, the Institut de Ciencies de l’Espai (IEEC/CSIC), the Institut de Fisica d’Altes Energies, Lawrence Berkeley National Laboratory, the Ludwig Maximilians Universitat Munchen and the associated Excellence Cluster Universe, the University of Michigan, NSF’s NOIRLab, the University of Nottingham, the Ohio State University, the University of Pennsylvania, the University of Portsmouth, SLAC National Accelerator Laboratory, Stanford University, the University of Sussex, and Texas A\&M University.
BASS is a key project of the Telescope Access Program (TAP), which has been funded by the National Astronomical Observatories of China, the Chinese Academy of Sciences (the Strategic Priority Research Program “The Emergence of Cosmological Structures” Grant \# XDB09000000), and the Special Fund for Astronomy from the Ministry of Finance. The BASS is also supported by the External Cooperation Program of Chinese Academy of Sciences (Grant \# 114A11KYSB20160057), and Chinese National Natural Science Foundation (Grant \# 12120101003, \# 11433005).
The Legacy Survey team makes use of data products from the Near-Earth Object Wide-field Infrared Survey Explorer (NEOWISE), which is a project of the Jet Propulsion Laboratory/California Institute of Technology. NEOWISE is funded by the National Aeronautics and Space Administration.
The Legacy Surveys imaging of the DESI footprint is supported by the Director, Office of Science, Office of High Energy Physics of the U.S. Department of Energy under Contract No. DE-AC02-05CH1123, by the National Energy Research Scientific Computing Center, a DOE Office of Science User Facility under the same contract; and by the U.S. National Science Foundation, Division of Astronomical Sciences under Contract No. AST-0950945 to NOAO.
The Photometric Redshifts for the Legacy Surveys (PRLS) catalogue used in this paper was produced thanks to funding from the U.S. Department of Energy Office of Science, Office of High Energy Physics via grant DE-SC0007914.

This research made use of Marvin, a core Python package and web framework for MaNGA data, developed by Brian Cherinka, José Sánchez-Gallego, Brett Andrews, and Joel Brownstein (\citealt{2019AJ....158...74C}).
SDSS is managed by the Astrophysical Research Consortium for the Participating Institutions of the SDSS Collaboration including the Brazilian Participation Group, the Carnegie Institution for Science, Carnegie Mellon University, the Chilean Participation Group, the French Participation Group, Harvard-Smithsonian Center for Astrophysics, Instituto de Astrofísica de Canarias, The Johns Hopkins University, Kavli Institute for the Physics and Mathematics of the Universe (IPMU)/University of Tokyo, the Korean Participation Group, Lawrence Berkeley National Laboratory, Leibniz Institut für Astrophysik Potsdam (AIP), Max-Planck-Institut für Astronomie (MPIA Heidelberg), Max-Planck-Institut für Astrophysik (MPA Garching), Max-Planck-Institut für Extraterrestrische Physik (MPE), National Astronomical Observatories of China, New Mexico State University, New York University, University of Notre Dame, Observatório Nacional/MCTI, The Ohio State University, Pennsylvania State University, Shanghai Astronomical Observatory, United Kingdom Participation Group, Universidad Nacional Autónoma de México, University of Arizona, University of Colorado Boulder, University of Oxford, University of Portsmouth, University of Utah, University of Virginia, University of Washington, University of Wisconsin, Vanderbilt University, and Yale University. The MaNGA data used in this work is publicly available at \url{http://www.sdss.org/dr17/manga/manga-data/}.

\end{acknowledgments}

\bibliography{sample7}
\bibliographystyle{aasjournal}

\begin{figure*}
	\includegraphics[width=\textwidth]{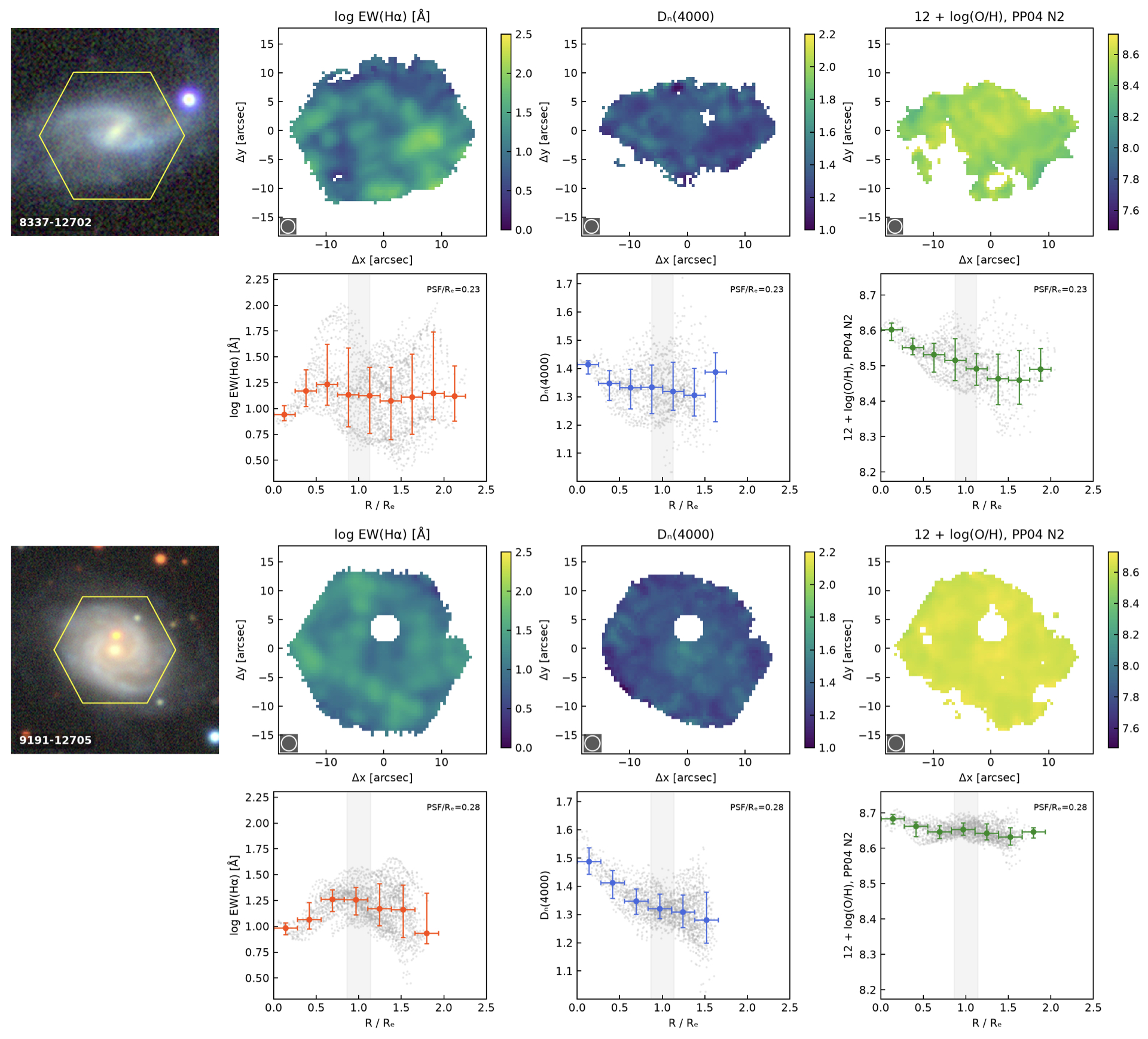}
    \caption{\z{
    MaNGA maps and radial profiles for the four observed members of same-winding systems with lower-SF companions. 
    For each galaxy, the upper row shows the DESI color image with the MaNGA IFU footprint in yellow and the plate--IFU identifier, followed by maps of $\log[\mathrm{EW}(\mathrm{H}\alpha)]$, $D_n(4000)$, and the N2-based oxygen abundance, $12\,+\,\log(\rm O/H)$. 
    Purple and yellow indicate smaller and larger values, respectively; the circles in the map corners mark the PSF scale. 
    The lower panels show the corresponding measurements versus galactocentric radius, $R/R_e$, with valid spaxels in gray and annular medians in red, blue, and green. 
    Horizontal bars give the annulus boundaries; vertical bars span the $16^{\rm th}$--$84^{\rm th}$ percentiles of the spaxel values within each annulus and describe spatial variation, rather than uncertainty on the median. 
    The annulus width is $\delta\,=\,\max[0.25,\,\mathrm{FWHM}/R_e]$, with at least five valid spaxels per diagnostic. 
    The shaded region marks the reference annulus, $1\,-\,\delta/2\,\leq \,R/R_e\,<\,1\,+\,\delta/2$, used for the internal residuals in Figure~\ref{fig:all_manga}. 
    The adopted $\mathrm{FWHM}/R_e$ is shown in each radial panel.
    }}
    \label{fig:manga_map1}
\end{figure*}

\begin{figure*}
	\includegraphics[width=\textwidth]{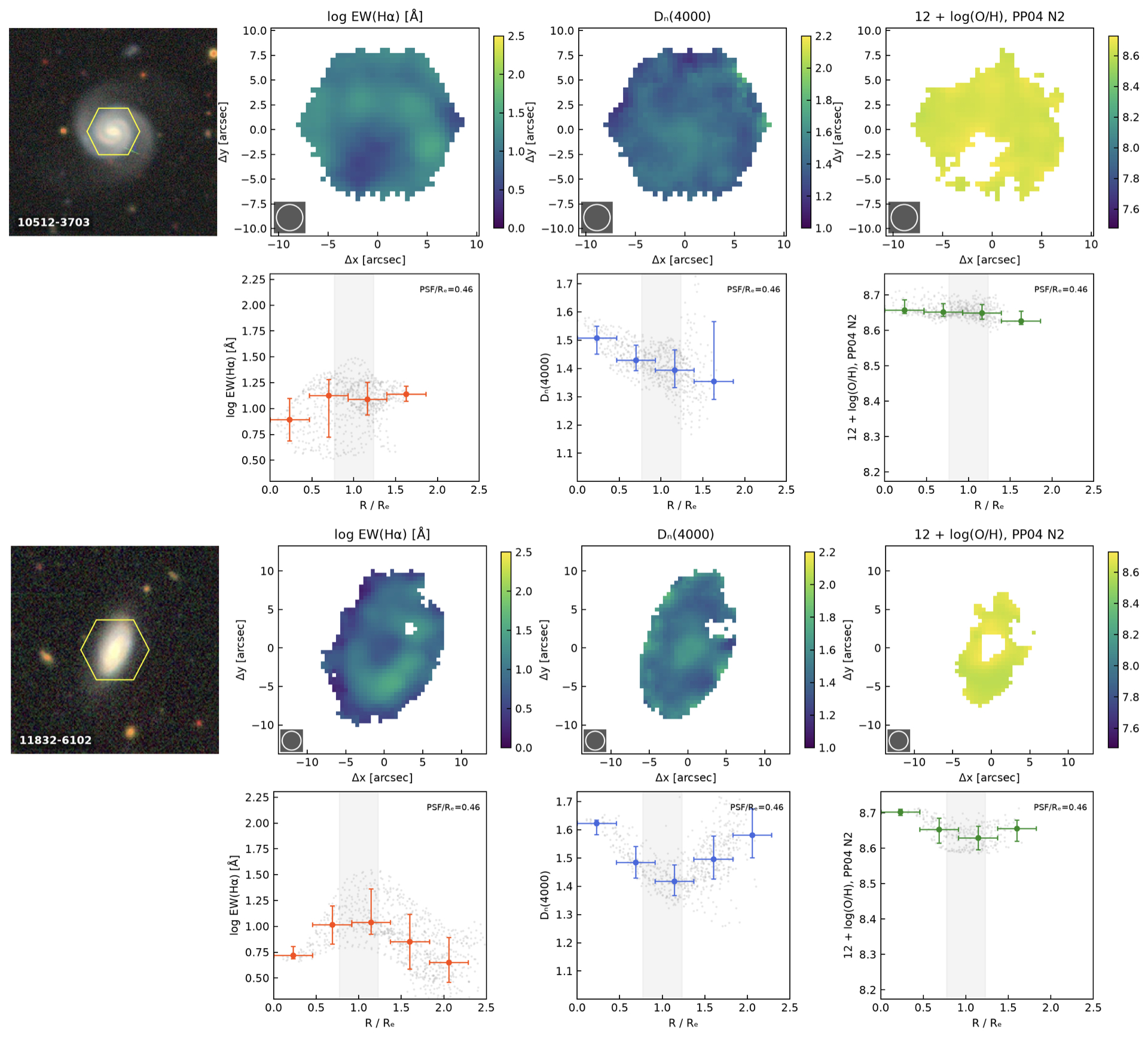}
    \addtocounter{figure}{-1}
    \caption{Continued.
    }
\end{figure*}

\begin{figure*}
	\includegraphics[width=\textwidth]{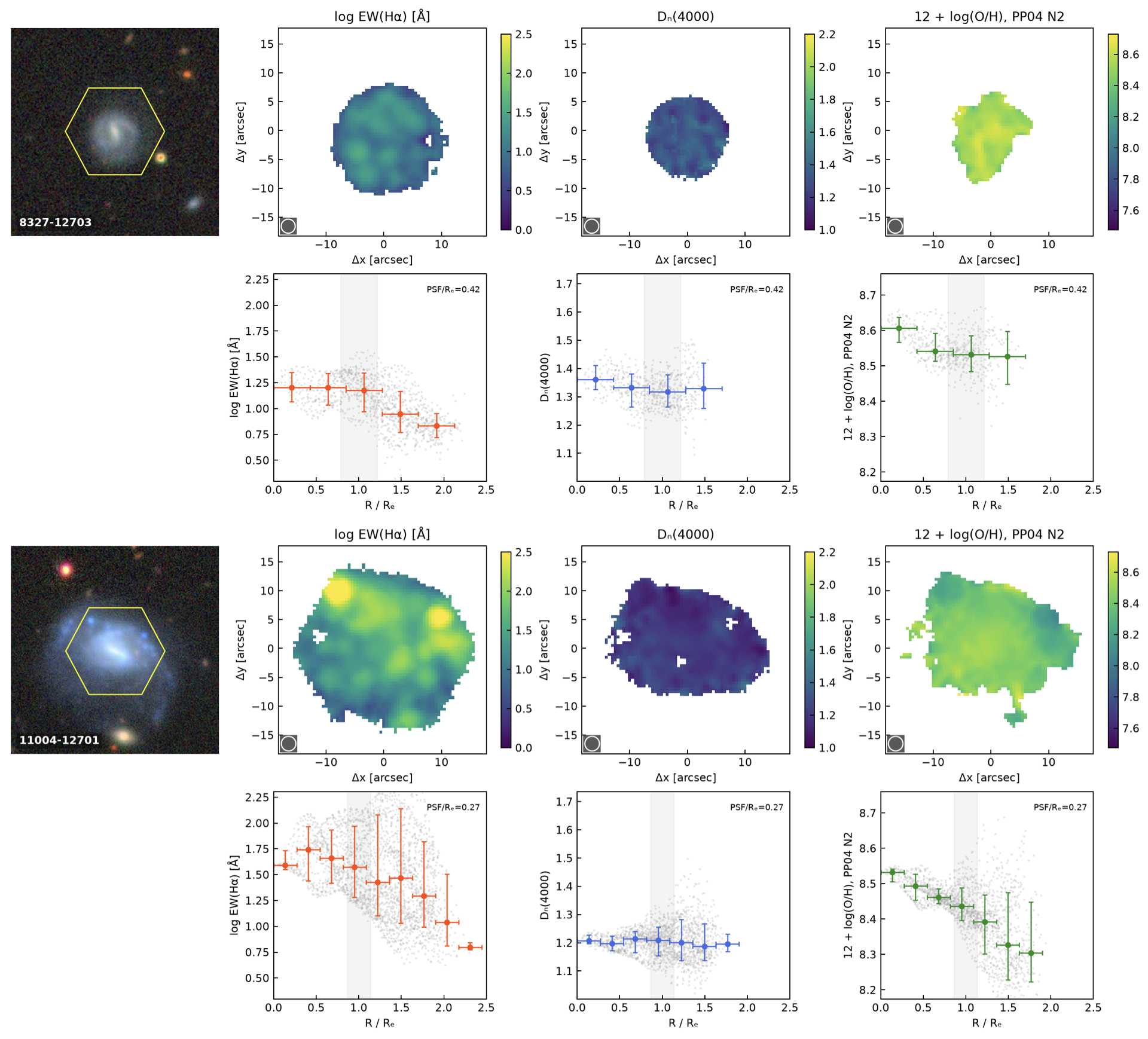}
    \caption{\z{
    Same as Figure~\ref{fig:manga_map1}, but for the four observed members of same-winding systems with higher-SF companions.
    }}
    \label{fig:manga_map2}
\end{figure*}

\begin{figure*}
	\includegraphics[width=\textwidth]{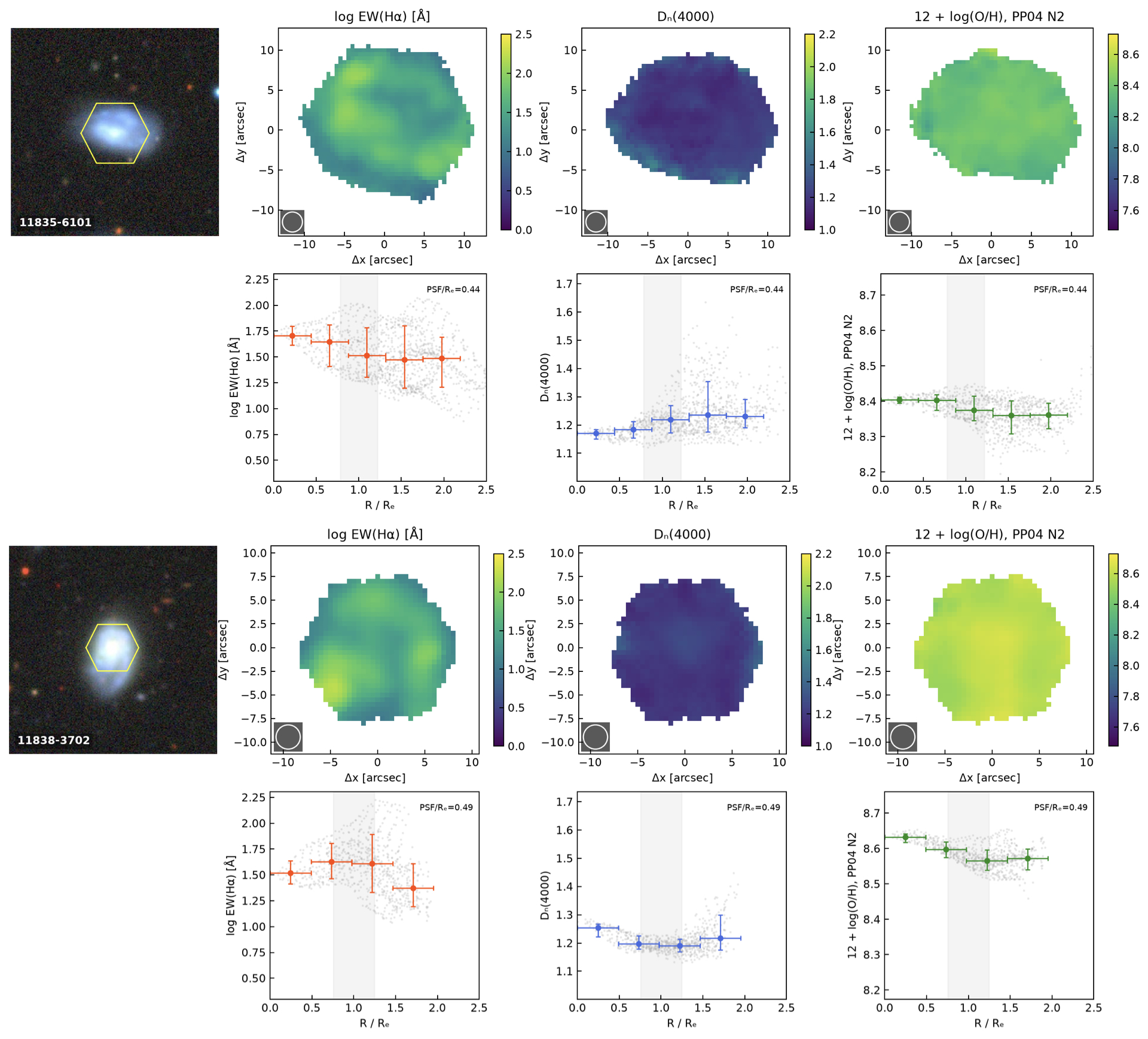}
    \addtocounter{figure}{-1}
    \caption{Continued.
    }
\end{figure*}

\begin{figure*}
	\includegraphics[width=\textwidth]{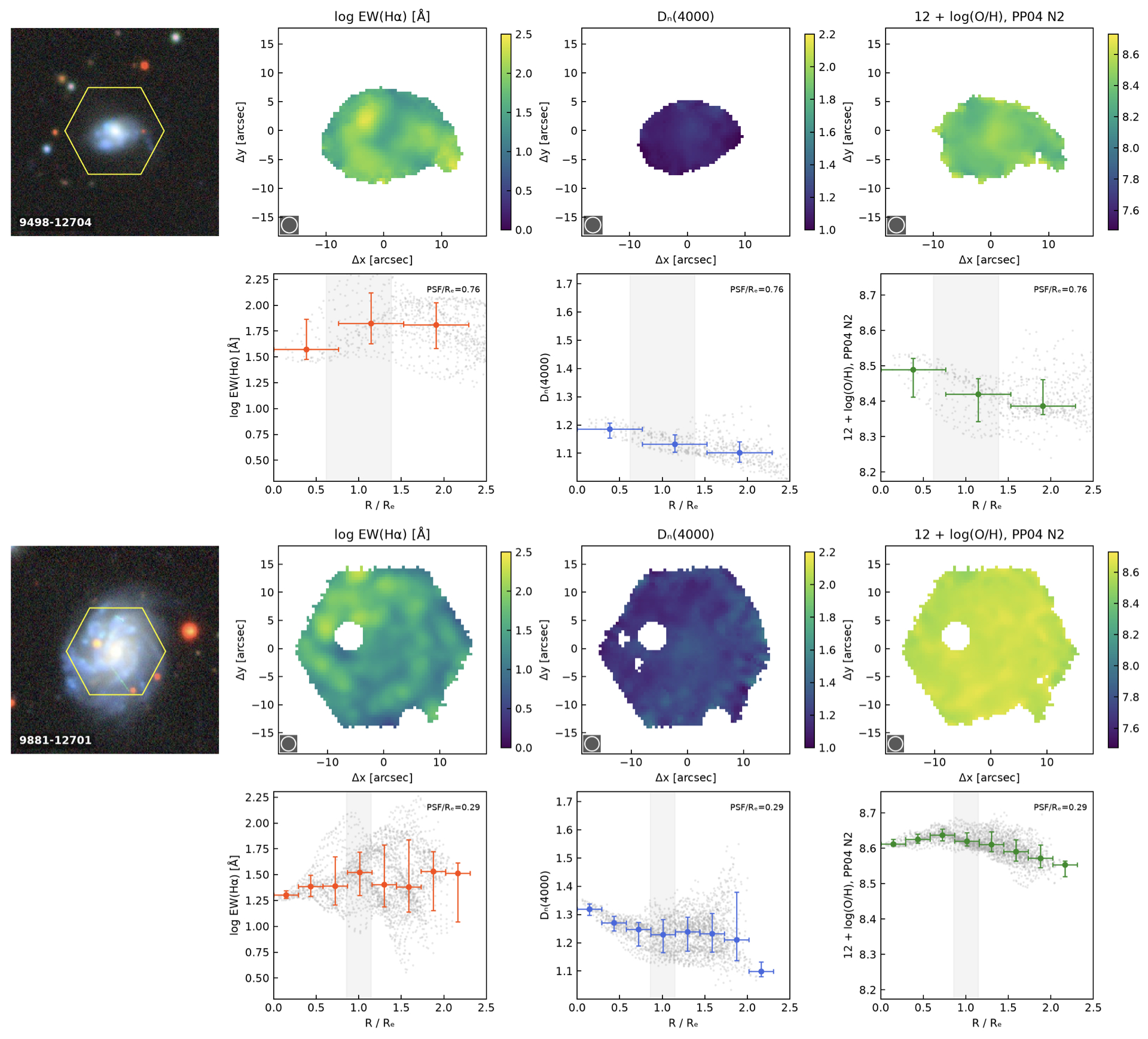}
    \caption{\z{
    Same as Figure~\ref{fig:manga_map1}, but for the six observed members of opposite-winding systems with lower-SF companions.
    }}
    \label{fig:manga_map3}
\end{figure*}

\begin{figure*}
	\includegraphics[width=\textwidth]{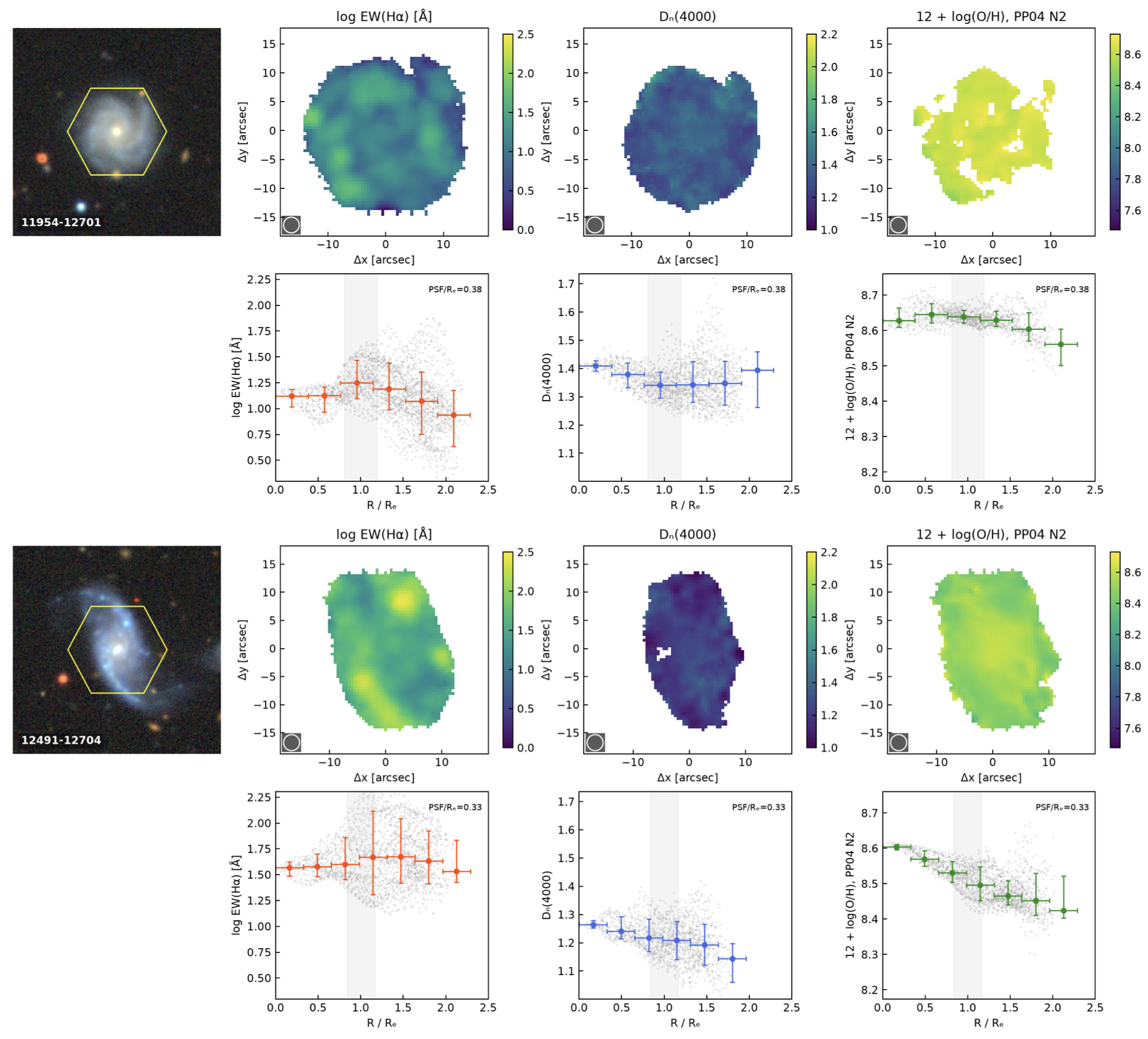}
    \addtocounter{figure}{-1}
    \caption{Continued.
    }
\end{figure*}

\begin{figure*}
	\includegraphics[width=\textwidth]{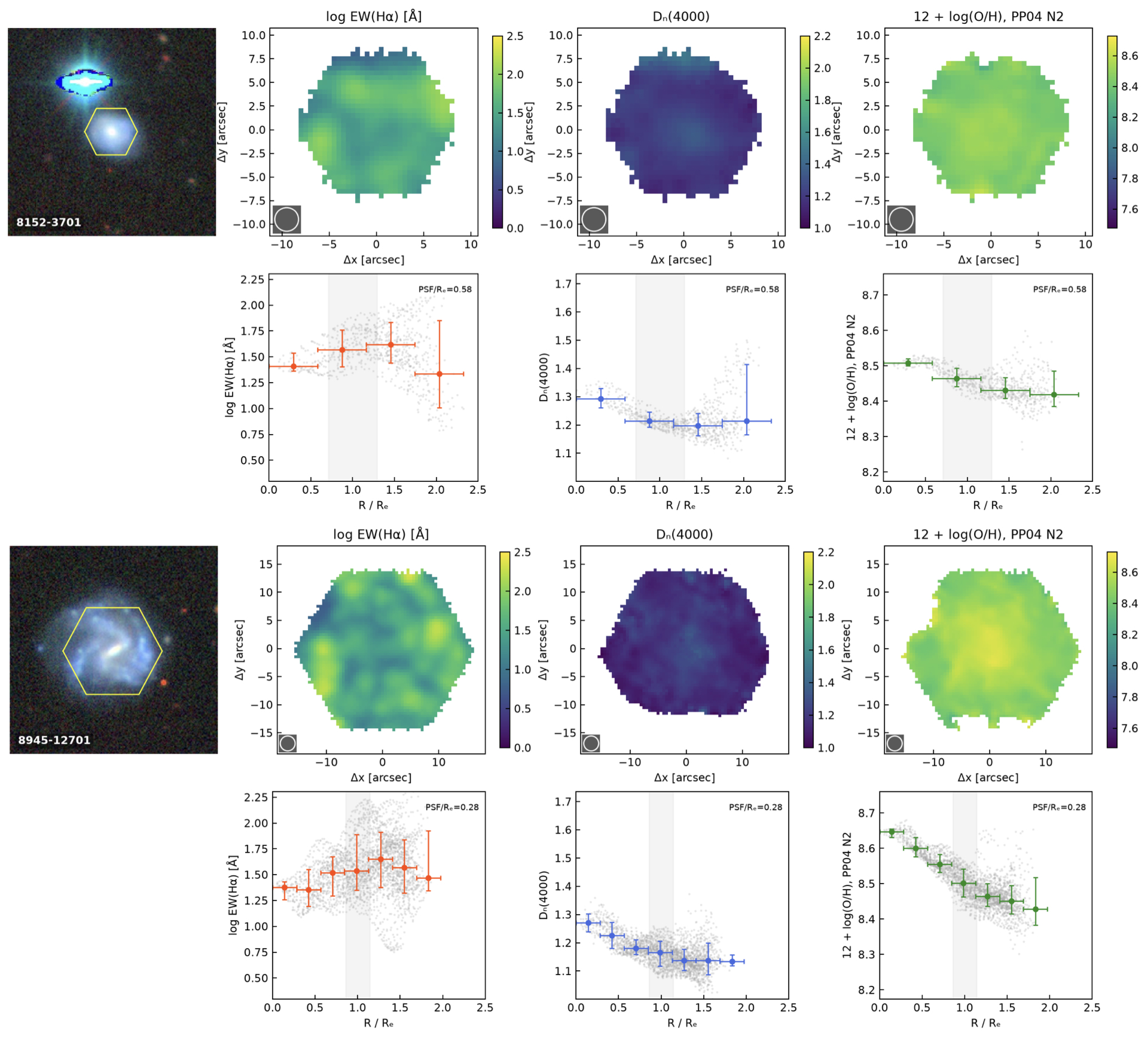}
    \addtocounter{figure}{-1}
    \caption{Continued.
    }
\end{figure*}

\begin{figure*}
	\includegraphics[width=\textwidth]{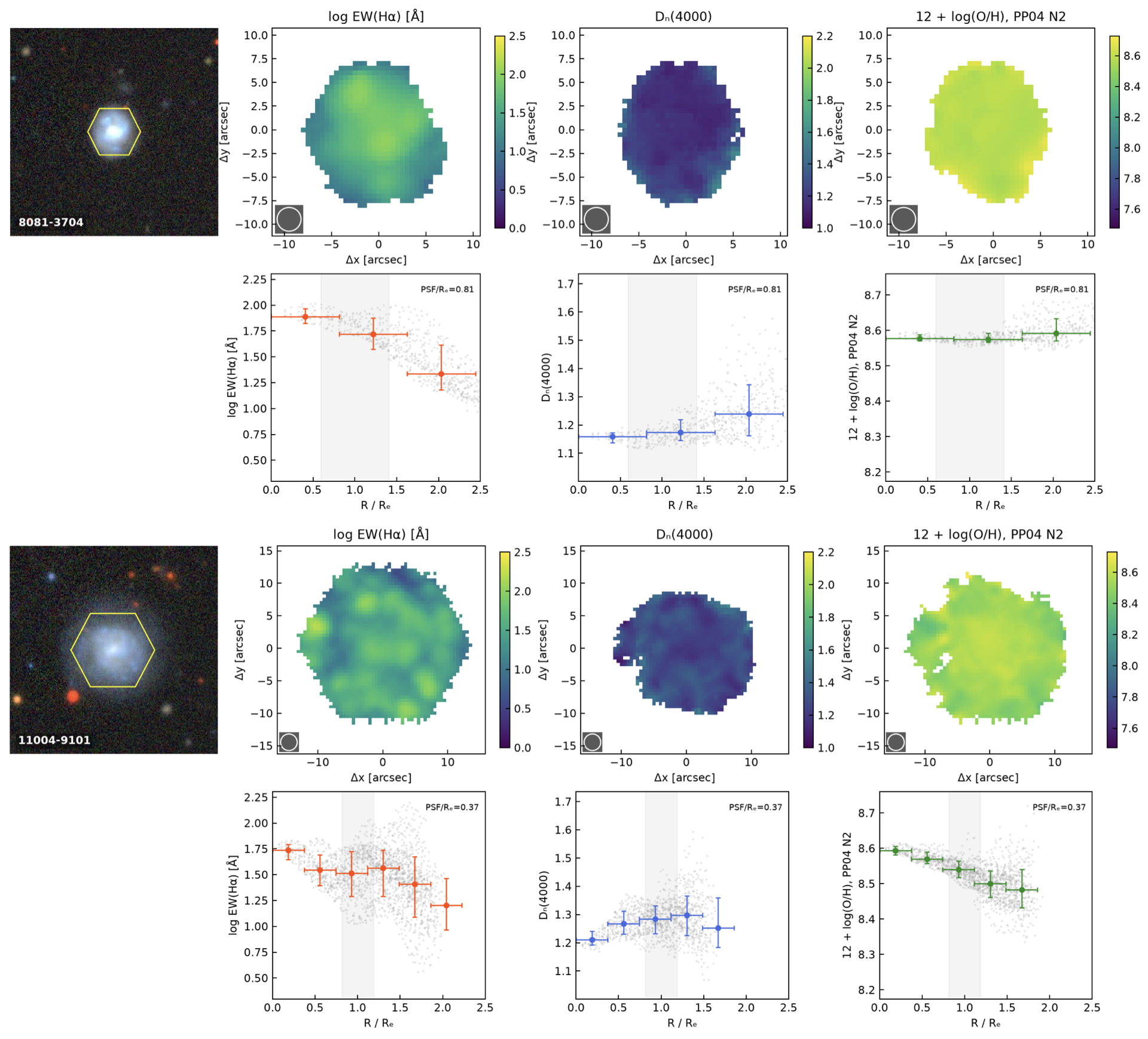}
    \caption{\z{
    Same as Figure~\ref{fig:manga_map1}, but for the three observed members of opposite-winding systems with higher-SF companions.
    }}
    \label{fig:manga_map4}
\end{figure*}

\begin{figure*}
	\includegraphics[width=\textwidth]{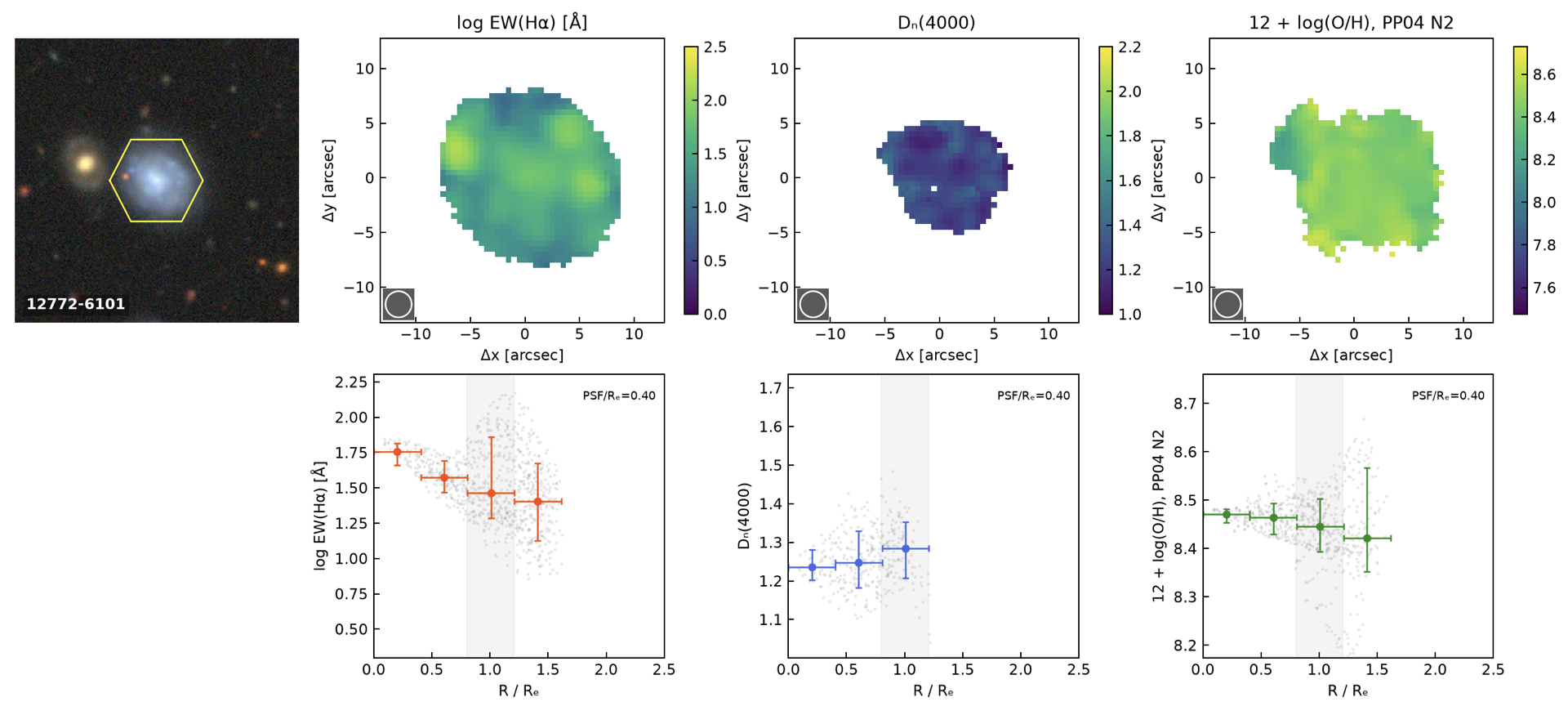}
    \addtocounter{figure}{-1}
    \caption{Continued.
    }
\end{figure*}

\begin{figure*}
	\includegraphics[width=\textwidth]{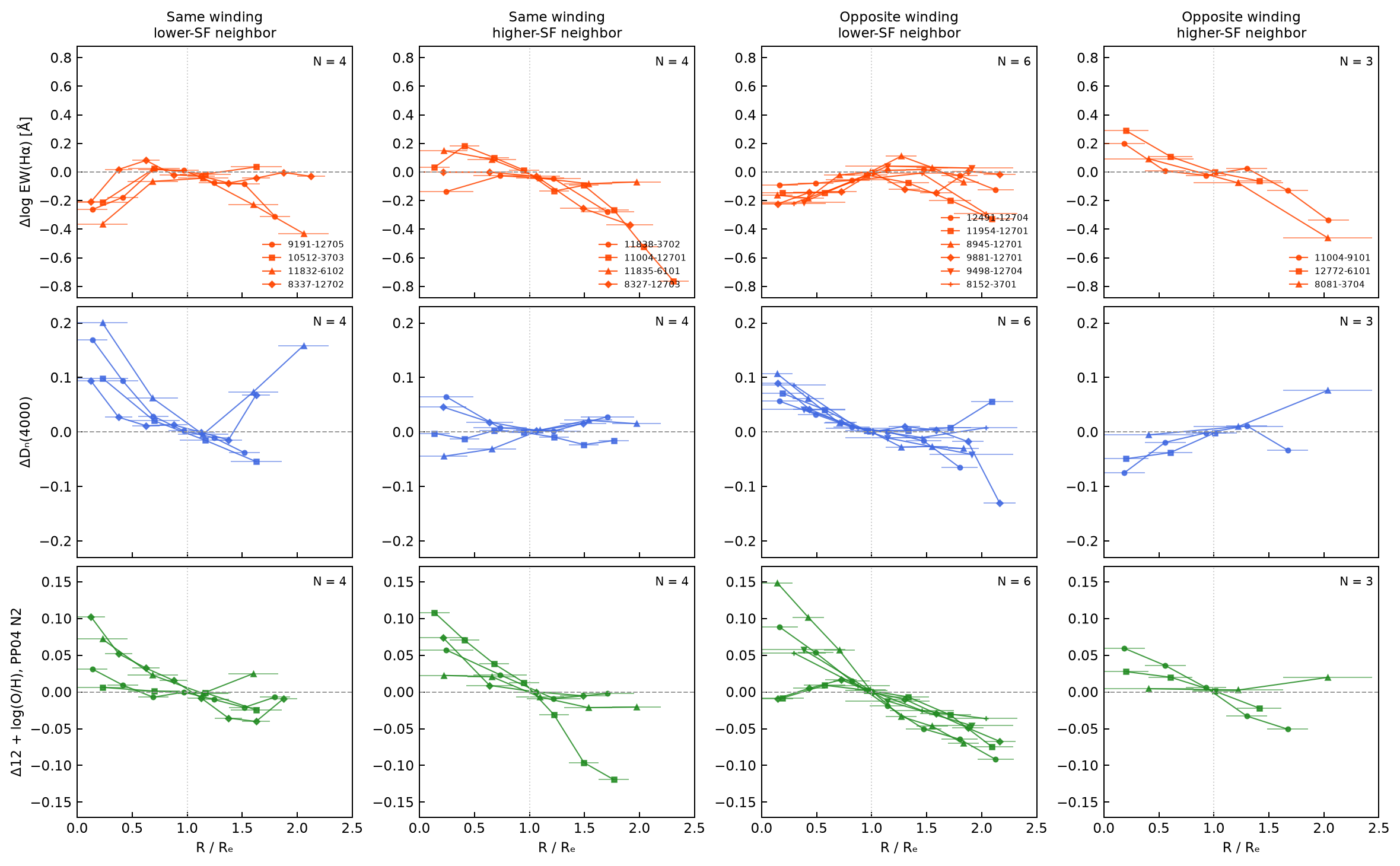}
    \caption{\z{
    Individual MaNGA radial residual profiles relative to each galaxy's own reference annulus near $R_e$. 
    The top, middle, and bottom rows show $\Delta\log[\rm EW(H\alpha)]$, $\Delta D_n(4000)$, and $\Delta[12\,+\,\log(\rm O/H)]$, respectively. 
    From left to right, the columns contain same-winding members with lower-SF companions, same-winding members with higher-SF companions, opposite-winding members with lower-SF companions, and opposite-winding members with higher-SF companions, comprising four, four, six, and three observed galaxies. 
    Each connected series represents one galaxy, identified by its symbol and plate--IFU label in the upper panels; no population stacking is applied. 
    Points are residuals of the annular medians shown in Figures~\ref{fig:manga_map1}--\ref{fig:manga_map4}, and horizontal bars span the annuli. 
    The horizontal dashed line marks zero residual, and the vertical dotted line marks $R/R_e\,=\,1$. 
    These profiles measure internal spatial contrasts, rather than offsets from isolated galaxies. 
    }}
    \label{fig:all_manga}
\end{figure*}

\end{document}